\let\KernelLabel\label
\documentclass[aps,pre,reprint,amsmath,amssymb,
longbibliography,floatfix,nofootinbib,superscriptaddress]{revtex4-2}
\usepackage{graphicx}
\usepackage{booktabs}
\usepackage{etoolbox}
\usepackage{microtype}
\makeatletter
\AtBeginEnvironment{thebibliography}{\lefthyphenmin=2\relax\righthyphenmin=2\relax\setlength{\spaceskip}{0.316em plus 0.22em minus 0.1em}}
\IfFormatAtLeastTF{2023-06-01}{\let\label\KernelLabel\let\ltx@label\label}{}
\patchcmd{\@bibdataout@aps}{author="08"}{author="48"}{}{}
\makeatother
\usepackage{xcolor}
\usepackage[colorlinks=true,linkcolor=blue,citecolor=blue,
            urlcolor=blue,bookmarksnumbered=true]{hyperref}

\newcommand{\thot}{\tilde t_h}
\newcommand{\tcold}{\tilde t_c}
\newcommand{\tper}{\tilde t_p}
\newcommand{\ww}{\tilde W}

\newcommand{\JXNU}{\affiliation{School of Physics, Jiangxi Normal University, Nanchang 330022, China}}
\newcommand{\NCHU}{\affiliation{Key Laboratory of Opto-Electronic Information Science and Technology of Jiangxi Province, Nanchang Hangkong University, Nanchang 330063, China}}
\newcommand{\ec}{\eta_{C}}
\newcommand{\ps}{\tilde P^{*}}
\newcommand{\pp}{\tilde P}
\newcommand{\sig}{\tilde{\sigma}}
\newcommand{\etafix}{\eta_{\mathrm{fix}}}
\newcommand{\taufix}{\tau_{\mathrm{fix}}}
\newcommand{\cost}{\mathcal{C}}
\newcommand{\mainresult}[1]{{\normalfont\bfseries\fontshape{it}\selectfont #1}}
\newcommand{\OO}{\mathcal{O}}
\begin{document}
\renewcommand{\itshape}{\upshape}
\renewcommand{\slshape}{\upshape}

\newcommand{\papertitle}{Efficiency cost of maximum-power time allocation in low-dissipation heat engines}
\hypersetup{pdftitle={\papertitle},
 pdfauthor={Zhuolin Ye, Xiaojie Sheng, Yingying Hu, Zhongmin Liu, Xian-Ye Wu}}
\title{\papertitle}
\author{Zhuolin Ye}\JXNU
\author{Xiaojie Sheng}\JXNU
\author{Yingying Hu}\NCHU
\author{Zhongmin Liu}\email{lzm123012@163.com}\JXNU
\author{Xian-Ye Wu}\email{xywu@jxnu.edu.cn}\JXNU

\begin{abstract}
How much efficiency is lost at fixed power by retaining the
contact time ratio that maximizes power? For a low-dissipation
Carnot-like engine, we compare proportional lengthening of both
contacts with joint optimization of their durations at the same
power $0<P<P^*$, where $P^*$ is the maximum power. The joint
optimum has a shorter period and a smaller hot time fraction.
We derive a sharp bound on the loss as a fraction of the optimal
gain over the efficiency $\eta^*$ at maximum power. For
$T_c/T_h=1/2$, proportional lengthening retains more than
$98.47\%$ of this gain at every such power and every positive
dissipation ratio. As $P\to P^*$, the retained fraction and the
relative spacing of the two allocations that yield $\eta^*$
approach a common limit. A rational parameterization of stationary
cycles expresses the contact times, power, and efficiency in terms
of a single scaled time ratio. An exact identity proves that the
optimum is unique and expresses the excess rates of heat input
and entropy production as weighted sums of squared deviations
in period and allocation at the prescribed power.
A quartic approximation with a period correction delivers the
prescribed power with an efficiency error of order $(1-P/P^*)^{7/2}$
near maximum power.
\end{abstract}
\maketitle
\lefthyphenmin=2\relax
\righthyphenmin=3\relax

\section{Introduction}\label{sec:intro}

A small reduction in power can markedly increase the efficiency
of a heat engine
\cite{HolubecRyabov2015,HolubecErratum2016,HolubecRyabov2016}.
For a low-dissipation (LD) Carnot-like engine \cite{Esposito2010},
the largest gain over the efficiency $\eta^*$ at maximum power
$P^*$ scales as $\sqrt{1-P/P^*}$ as $P$ approaches $P^*$ from
below \cite{HolubecRyabov2016}. How much of this gain can the
engine realize simply by lengthening both thermal contacts by
the same factor? Consider an engine with Carnot efficiency
$\ec=0.5$ and cold-to-hot dissipation ratio $\sigma_c/\sigma_h=2$.
At maximum power each contact lasts half the cycle period $t_p^*$
and $\eta^*\simeq0.2857$. Proportional lengthening to
$t_p\simeq1.462t_p^*$ gives $\eta\simeq0.3598$ at $0.9P^*$.
Optimizing both contact times at the same power raises the
efficiency to $0.3607$. The hot contact now occupies $47.36\%$
of a shorter period, $t_p\simeq1.458t_p^*$. Adopting this
fraction while keeping the period of the proportionally
lengthened cycle would reduce the power to $0.8987P^*$.
The efficiency gap at $0.9P^*$ measures the cost of retaining
the maximum-power time ratio. We seek a sharp bound on this
cost as a fraction of the full gain over $\eta^*$.

Power--efficiency bounds are known for steady-state engines
\cite{RyabovHolubec2016}, minimally nonlinear engines at maximum
and arbitrary power \cite{IzumidaOkuda2012,LongLiu2016}, and
cyclic engines
\cite{MaXuDongSun2018,ZhaoGongTu2022,ZhaiYueSun2026,MaFu2025}.
For LD engines the optimal efficiency curve depends on the
dissipation ratio \cite{YeHolubec2025,Zhai2026}. To understand
why the optimal allocation changes with power, consider the
work lost on each isotherm. It equals the reservoir temperature
times the entropy produced \cite{Esposito2010}. Both losses
vary inversely with contact time, so scaling the two times by
the same factor preserves the allocation that minimizes their
sum. The maximum-power allocation thus maximizes work at every
fixed period \cite{HolubecRyabov2016,Esposito2010}. At this
allocation, each $0<P<P^*$ admits two periods
\cite{HolubecRyabov2016}. The longer cycle absorbs more heat
and rejects less per cycle, giving it the higher efficiency.
Starting from this cycle, transfer a little time from the hot
contact to the cold one at fixed period. The absorbed heat
decreases to first order, whereas
the power loss is of second order because work is stationary.
On the longer branch, shortening the period by a second-order
amount restores the prescribed power \cite{HolubecRyabov2016}.
The heat input rate therefore falls to first order, raising the
efficiency at unchanged power.

To quantify this effect, we maximize efficiency twice at the same
$0<P<P^*$. We first retain the maximum-power ratio $t_c^*/t_h^*$,
which need not be unity, and then allow both contact times to
vary subject only to the power constraint. The ratio $t_c/t_h$
specifies the allocation. For a given ratio, the stationarity
condition for efficiency at fixed power is linear in $1/t_h$.
Solving it fixes the period and gives a rational parameterization
of both stationary branches in terms of a scaled time ratio
(Sec.~\ref{sec:parameterization}). Holubec and Ryabov
\cite{HolubecRyabov2016} related the power loss to the period and
hot time fraction, thereby specifying the feasible pairs at each
power. The entropy-current bound of Ref.
\cite{ShengHuYe2026} gives the minimum heat input rate. We link
these results through an exact identity for the efficiency loss
of any feasible cycle (Sec.~\ref{sec:gap}). The identity proves
global optimality on one stationary branch. It expresses the
excess heat input rate and the accompanying excess entropy
production rate in terms of the same two squared deviations
in period and allocation. Both rates are measured relative
to the optimal cycle at the prescribed power.
The negative logarithmic slope of the optimal efficiency curve
sets the weight of these deviations and diverges near maximum
power. The power constraint couples the deviations, so the gain
from relaxing the ratio constraint includes the accompanying
adjustment of the period.

At every $0<P<P^*$, joint optimization gives a shorter period
and a smaller hot time fraction than proportional lengthening.
Section~\ref{sec:timing}
shows that the temperature ratio $T_c/T_h$ alone sets a sharp
upper bound on the fraction of the optimal gain forgone by
retaining the maximum-power time ratio. For $T_c/T_h=1/2$,
proportional lengthening retains more than $98.47\%$ of the
gain for every positive dissipation ratio. The bound is
approached as $P\to P^*$ at $\sigma_c/\sigma_h=T_c/T_h$,
where the isotherms produce equal entropy at maximum power.
The reciprocal ratio gives equal work losses at maximum power
and the widest feasible interval of hot time fractions.
We can estimate the retained fraction without first finding
the optimum. At fixed power, the efficiency crosses $\eta^*$
once on each of the long- and short-period branches as the hot
time fraction varies. As $P\to P^*$, the separation of the crossings
relative to the interval width and the retained fraction
approach a common limit. The relative width differs from this
limit by $\OO(1-P/P^*)$, whereas the retained
fraction generally has a square-root correction. The crossings
and the interval endpoints then locate the optimal
hot time fraction to within $\OO(1-P/P^*)$, with an efficiency
loss of $\OO((1-P/P^*)^{3/2})$.

To resolve the small efficiency gap in the opening example,
an approximate cycle must deliver the prescribed power.
Truncating the stationarity condition at fixed power [Eq.~(B13)
of Ref.~\cite{YeHolubec2021}] at fourth order can leave no real
root. We expand power along the optimal branch as a function of
the hot time fraction and truncate the series at fourth order.
After examining the convergence of this and related series in
Sec.~\ref{sec:convergence}, we show in Sec.~\ref{sec:inverse}
that the quartic has a unique physical solution at every
$0<P<P^*$. The resulting cycle exceeds the requested power.
Lengthening both contacts at the inferred ratio restores the
target power and reduces the efficiency error to
$\OO((1-P/P^*)^{7/2})$ near maximum power.
Section~\ref{sec:numerical} compares the approximations with
direct optimization over both contact times, and
Sec.~\ref{sec:end} summarizes the results and outlines future work.

\section{The cost of timing errors at fixed power}\label{sec:front}
\subsection{Model and efficiency at maximum power}

In a finite-time cycle, work depends on the branch durations
\cite{Andresen1977,Rubin1979a,Rubin1979b,AndresenSalamonBerry1984,AndresenBerryOndrechenSalamon1984}. Our
LD engine contacts reservoirs at $T_h>T_c>0$ for times
$t_h,t_c>0$. The working medium gains entropy $\Delta S>0$ on
the hot isotherm and loses it on the cold one. The
entropy-conserving adiabats take negligible time. The entropy
produced on each isotherm is $\sigma_i/t_i$. The dissipation
coefficients $\sigma_i>0$ ($i=h,c$) have units of entropy
times time. The heat absorbed and the magnitude of the heat released
are \cite{Esposito2010,SchmiedlSeifert2008}
\begin{equation}
 Q_h=T_h\left(\Delta S-\frac{\sigma_h}{t_h}\right),\qquad
 Q_c=T_c\left(\Delta S+\frac{\sigma_c}{t_c}\right).
 \label{eq:heat}
\end{equation}
We vary only $t_h$ and $t_c$ at fixed $T_h,T_c,\Delta S$,
and $\sigma_i$, neglecting heat leaks
\cite{YeHolubec2025,HuangGuoChen2015}.

Minimizing entropy production \cite{Salamon1980} along a slowly
driven path of fixed thermodynamic length
\cite{SalamonBerry1983,Crooks2007} gives the inverse-time law.
The dissipation metric sets the optimal schedule
\cite{SivakCrooks2012,Zulkowski2012,BrandnerSaito2020}. In
stochastic engines \cite{Sekimoto1998,Seifert2012}, including
colloidal engines
\cite{BlickleBechinger2012,MartinezBrownian2016,Martinez2017}, the
coefficients depend on the protocol
\cite{SchmiedlSeifert2007,Aurell2011,Bauer2016,Ye2022Control} and
cycle path \cite{Abiuso2020,ChenShortcut2022}. Gas experiments
have tested inverse-time entropy production \cite{MaTest2020} and
the power--efficiency relation \cite{ZhaiTest2023}. The
heat-transfer law limits the applicability of the LD model
\cite{GonzalezCarnot2017,Johal2017,ZhangHuang2020}.

In one cycle of duration $t_p=t_h+t_c$, the engine delivers work
$W=Q_h-Q_c$ at power $P=W/t_p$ and efficiency $\eta=W/Q_h$.
We use the dimensionless variables
\begin{align}
 \tilde t_i&=\frac{t_i\Delta S}{\sigma_h}
 \quad(i=h,c,p),\qquad \sig=\frac{\sigma_c}{\sigma_h},
 \label{eq:scale}\\
 \ww&=\frac{W}{T_h\Delta S},\qquad
 \pp=\frac{\sigma_h P}{T_h(\Delta S)^2}.
 \label{eq:units}
\end{align}
With $\ec=1-T_c/T_h$ and $\tper=\thot+\tcold$,
Eq.~\eqref{eq:heat} gives
\begin{align}
 \ww&=\ec-\frac{1}{\thot}
     -\frac{(1-\ec)\sig}{\tcold},\label{eq:work}\\
 \pp&=\frac{\ww}{\tper},\qquad
 \eta=\frac{\ww}{1-1/\thot}.
 \label{eq:power}
\end{align}
Positive work requires $Q_h>Q_c>0$, so that $\thot>1$.

At fixed period \cite{CalvoTime2015,GonzalezTime2016}, maximum
work requires minimum total loss in Eq.~\eqref{eq:work}. By
Cauchy--Schwarz,
$1/\thot+(1-\ec)\sig/\tcold\ge
[1+\sqrt{(1-\ec)\sig}]^2/\tper$.
Equality fixes the time ratio. Maximizing power over the period then
gives the starred quantities \cite{Esposito2010,Johal2019},
\begin{equation}
 b\equiv\frac{\tcold^*}{\thot^*}
 =\sqrt{(1-\ec)\sig},\qquad
 \thot^*=\frac{2(1+b)}{\ec}.
 \label{eq:times}
\end{equation}
Here $b^2=T_c\sigma_c/(T_h\sigma_h)$ is the ratio of
the energy-loss coefficients. Thus
\begin{equation}
 \ps=\frac{\ec^2}{4(1+b)^2},\qquad
 \eta^*=\frac{\ec(1+b)}{2(1+b)-\ec}.
 \label{eq:max}
\end{equation}
The efficiency at maximum power lies between $\ec/2$ and
$\ec/(2-\ec)$ \cite{Esposito2010,ZhaoGongTu2022}.
Near equilibrium the leading term $\ec/2$ also occurs
in kinetic models \cite{IzumidaOkuda2008,IzumidaOkuda2009}
and in linear response under tight coupling
\cite{VanDenBroeck2005,Proesmans2016}. At $\sig=1$,
Eq.~\eqref{eq:max} reduces to the Curzon--Ahlborn efficiency
$1-\sqrt{1-\ec}$ \cite{CurzonAhlborn1975}, with quadratic
term $\ec^2/8$ \cite{Esposito2009,ShengTu2015}.

\subsection{Rational parameterization of stationary cycles}
\label{sec:parameterization}

Let $\eta_{\max}(p)$ denote the maximum efficiency at load
$p=P/P^*=\pp/\ps$, with $\eta_{\max}(1)=\eta^*$. We keep the
engine parameters fixed even as $p\to0$ (see
Ref.~\cite{HolubecRyabov2017} for the effect of varying them).
The optimum depends on the controls \cite{GonzalezTrade2017}
and the objective \cite{deTomas2012,deTomas2013}. At fixed
$0<p<1$, we vary both contact times to maximize $\eta$, or
equivalently to minimize the heat input rate $P/\eta$.

The constrained stationary points of $\eta$ trace two branches
as $p$ varies. A common parameter follows from the entropy
production. Extending contact $i$ by $dt_i$ reduces it by
$(\sigma_i/t_i^2)\,dt_i$ to first order. The ratio of the
marginal reductions, $(\sigma_h/t_h^2)/(\sigma_c/t_c^2)$, is
invariant under proportional lengthening. Its square root
$v=t_c/(t_h\sqrt{\sig})$ specifies the allocation independently
of the period.

The power gradient vanishes only at $P^*$, where
$\pp=1/\thot^2=b^2/\tcold^2$. At lower positive loads an extremum
of $\eta$ requires parallel gradients of $\eta$ and $\pp$
with respect to the contact times. Their Jacobian is
\begin{equation}
 \frac{\partial(\eta,\pp)}{\partial(\thot,\tcold)}
 =\frac{(1-\ec)\ww}{(\thot-1)^2\tper^2}
 \left[\frac{\sig(\thot^2-2\tper)}{\tcold^2}-1\right].
 \label{eq:jac}
\end{equation}
Since $\ww>0$, the Jacobian vanishes when
\begin{subequations}\label{eq:stationary}
\begin{equation}
 \thot=1+\sqrt{1+2\tcold+\tcold^2/\sig}.
 \label{eq:conic}
\end{equation}
Equivalently, dividing $\thot^2-\tcold^2/\sig=2\tper$
by $\thot^2$ gives
\begin{equation}
 1-v^2=\frac{2\tper}{\thot^2}
 =\frac{2(1+v\sqrt{\sig})}{\thot}.
 \label{eq:ratio}
\end{equation}
\end{subequations}
At maximum power, Eq.~\eqref{eq:times} gives
$v=r\equiv\sqrt{T_c/T_h}$. For $0<v<1$, the stationarity
condition~\eqref{eq:ratio} fixes the period. Solving this linear
equation for $1/\thot$ eliminates the radical in
Eq.~\eqref{eq:conic} and yields
\begin{equation}
 \thot(v)=\frac{2(1+v\sqrt{\sig})}{1-v^2},\qquad
 \tcold(v)=v\sqrt{\sig}\,\thot(v).
 \label{eq:dur}
\end{equation}
Equation~\eqref{eq:dur} gives a one-to-one rational
parameterization of the stationary curve. Both times increase
strictly with $v$. Heat-engine operation requires $\ww>0$.
Equation~(24)
of Ref.~\cite{ShengHuYe2026} gives the same times for an
entropy-current boundary of slope $v^2$. In terms of the hot time
fraction $\alpha=t_h/t_p=1/(1+v\sqrt{\sig})$, the stationary
period agrees with Eq.~(29) of Ref.~\cite{YeHolubec2025},
\begin{equation}
 \tper=\frac{2\sig}{\sig\alpha^2-(1-\alpha)^2}.
 \label{eq:known}
\end{equation}
At $P^*$, $\alpha^*=1/(1+b)$.

Equations~\eqref{eq:work}, \eqref{eq:power}, and~\eqref{eq:dur}
also give $\eta$ and $\pp$ as rational functions of $v$,
\begin{subequations}\label{eq:front}
\begin{align}
 \eta(v)&=1-\frac{r^2[\sqrt{\sig}(1+v^2)+2v]}{vG(v)},\label{eq:etav}\\
 \pp(v)&=\frac{(1-v^2)G(v)\eta(v)}{4(1+v\sqrt{\sig})^3},
 \label{eq:pv}
\end{align}
\end{subequations}
where $G(v)=1+2v\sqrt{\sig}+v^2$. Primes denote derivatives with
respect to the argument. At fixed $r$ and $\sig$,
\begin{subequations}\label{eq:deriv}
\begin{align}
 \eta'(v)&=\frac{r^2[\sqrt{\sig}(1-v^2)^2+4v(v+\sqrt{\sig})^2]}
 {v^2G(v)^2}>0,\label{eq:etaderiv}\\
 \pp'(v)&=\frac{(r^2-v^2)G(v)^2}{4r^2(1+v\sqrt{\sig})^4}\,\eta'(v).
 \label{eq:pderiv}
\end{align}
\end{subequations}
As $v$ increases from $r$ to 1, reduced power falls strictly
from $\ps$ to zero and efficiency rises from $\eta^*$ to
$\ec$. Each $0<p<1$ selects a unique $v_0\in(r,1)$
satisfying $\pp(v_0)=p\ps$. Section~\ref{sec:gap} proves global
optimality on this branch.

\subsection{The efficiency loss at fixed power}\label{sec:gap}

At a prescribed power $P=pP^*$ with $0<p<1$, let $\eta$ be
the efficiency of any feasible pair $(t_h,t_c)$. We compare it
with the efficiency $\eta(v_0)$ of the stationary cycle on
$r<v_0<1$ at the same power. To determine which cycle is
more efficient, we multiply $\eta(v_0)-\eta$ by the reduced
heat input of the trial cycle and impose $\ww=p\ps\tper$
with a multiplier $\mu$,
\begin{equation}
 \begin{aligned}
 \mathcal L={}&\eta(v_0)(1-1/\thot)-\ww\\
 &+\mu\big(p\ps\tper-\ww\big).
 \end{aligned}
 \label{eq:lagrange}
\end{equation}
Stationarity of $\mathcal L$ with respect to both times
at $v_0$ requires
\begin{equation}
 \mu p\ps
 =\frac{1-\eta(v_0)+\mu}{\thot^{\,2}(v_0)}
 =\frac{(1+\mu)b^2}{\tcold^{\,2}(v_0)} .
 \label{eq:mult}
\end{equation}
Using $\tcold(v_0)/\thot(v_0)=v_0\sqrt{\sig}$ in the last
equality gives $v_0^2[1-\eta(v_0)+\mu]=r^2(1+\mu)$.
Hence
\begin{equation}
 \begin{aligned}
 \mu=\frac{v_0^2\eta(v_0)}{v_0^2-r^2}-1=\frac{r^2(1-v_0^2)(1+v_0\sqrt{\sig})}
 {(v_0^2-r^2)G(v_0)} .
 \end{aligned}
 \label{eq:mu}
\end{equation}
For $r<v_0<1$, $\mu>0$. By Eq.~\eqref{eq:mult}, the terms
in $\mathcal L$ containing $\tilde t_i$ sum to
$\mu p\ps[\tilde t_i+\tilde t_i^{\,2}(v_0)/\tilde t_i]$.
Subtracting their value at $\tilde t_i(v_0)$ completes the
square for each contact. Since $\mathcal L$ vanishes at the
stationary cycle and the constraint term vanishes at the prescribed
power, we obtain
\begin{equation}
 \eta(v_0)-\eta=\frac{\mu p\ps}{1-1/\thot}
 \sum_{i=h,c}\frac{[\tilde t_i-\tilde t_i(v_0)]^2}{\tilde t_i}.
 \label{eq:gap}
\end{equation}
All weights in Eq.~\eqref{eq:gap} are positive. The gap
vanishes only when both contact times equal their stationary
values. Thus $\eta(v_0)=\eta_{\max}(p)$, and this cycle is
the unique global maximizer. No expansion in the deviations
was made. Equation~\eqref{eq:gap} holds throughout the feasible
set, with weights that depend on the actual contact times.

To interpret $\mu$, differentiate along $p=\pp(v_0)/\ps$.
Equations~\eqref{eq:deriv} and~\eqref{eq:mu} give
\begin{subequations}\label{eq:slopeloss}
\begin{equation}
 -\frac{d\ln\eta_{\max}}{d\ln p}
 =-\frac{\pp(v_0)}{\eta(v_0)}
 \frac{\eta'(v_0)}{\pp'(v_0)}=\mu .
 \label{eq:sensitivity}
\end{equation}
Dividing Eq.~\eqref{eq:gap} by $\eta=p\ps\tper/(1-1/\thot)$
gives $\mu$ times the weighted sum divided by $\tper$,
independent of the time unit. Denote the optimal period and hot time
fraction by $t_{p,0}$ and $\alpha_0=\alpha(v_0)$. The
deviations in the hot and cold contact times are
$\alpha(t_p-t_{p,0})+t_{p,0}(\alpha-\alpha_0)$ and
$(1-\alpha)(t_p-t_{p,0})-t_{p,0}(\alpha-\alpha_0)$, respectively.
With weights $1/t_h$ and $1/t_c$ the cross terms cancel,
giving
\begin{equation}
 \begin{aligned}
 \frac{\eta_{\max}(p)-\eta}{\eta}
 &=-\frac{d\ln\eta_{\max}}{d\ln p}
 \left[\left(1-\frac{t_{p,0}}{t_p}\right)^2\right.\\
 &\hspace{8mm}\left.+
 \left(\frac{t_{p,0}}{t_p}\right)^2
 \frac{(\alpha-\alpha_0)^2}{\alpha(1-\alpha)}\right].
 \end{aligned}
 \label{eq:losslaw}
\end{equation}
\mainresult{Equations~\eqref{eq:gap} and~\eqref{eq:losslaw}
together constitute our first main result.}
Equation~\eqref{eq:gap} gives the efficiency loss in terms of
the two contact times. Equation~\eqref{eq:losslaw} expresses
the same loss, normalized by the actual efficiency, in terms
of the period and the hot time fraction. Denote the bracket
in Eq.~\eqref{eq:losslaw} by $B$. Its two terms describe
one feasible cycle. The power constraint couples the two
deviations, so neither term measures the effect of changing
one control alone.

The two cycles can have different periods. We therefore compare
their heat flows per unit time, averaging each over its own
period. Write $\dot Q_i=Q_i/t_p$ for $i=h,c$, with $\dot Q_c>0$
the rate of heat rejection. Subscript 0 denotes the optimum
at the same $P$. Since $\dot Q_h=P/\eta$ and
$\dot Q_{h,0}=P/\eta_{\max}(p)$, Eq.~\eqref{eq:losslaw} gives
\begin{equation}
 \dot Q_h-\dot Q_{h,0}
 =\dot Q_{h,0}\frac{\eta_{\max}(p)-\eta}{\eta}
 =\dot Q_{h,0}\,\mu B .
 \label{eq:excessheat}
\end{equation}
Thus $\mu B$ is the fractional excess heat input rate above
the minimum needed to sustain $P$. Since $\dot Q_c=\dot Q_h-P$,
any increase in the rate of heat input is matched by an equal
increase in the rate of heat rejection to the cold reservoir.

The working medium returns to its initial state after each cycle.
The mean total entropy production rate is therefore
$\dot S_{\mathrm{irr}}=\dot Q_c/T_c-\dot Q_h/T_h
=(\ec\dot Q_h-P)/T_c$. Subtracting the value for the optimal
cycle at the same power and reservoir temperatures gives
\begin{equation}
 \dot S_{\mathrm{irr}}-\dot S_{\mathrm{irr},0}
 =\frac{\ec}{T_c}(\dot Q_h-\dot Q_{h,0})
 =\frac{\ec}{T_c}\dot Q_{h,0}\,\mu B .
 \label{eq:excessentropy}
\end{equation}
\end{subequations}
The most efficient cycle thus minimizes both rates. By
Eq.~\eqref{eq:heat}, $\dot S_{\mathrm{irr}}=(\sigma_h/t_h+\sigma_c/t_c)/t_p$
is positive even at the optimum. Only the excess vanishes there.
The proportionality between
the two excess rates follows from the energy and entropy
balances of a cyclic engine coupled to two reservoirs. The LD
law fixes their dependence on the contact times through $B$
and the slope $\mu$.

Replacing $(t_{p,0},\alpha_0)$ in $B$ by $(t_p^*,\alpha^*)$
recovers the fractional power loss $1-p$
\cite{HolubecRyabov2016}. To relate
it to the entropy-current bound of Ref.
\cite{ShengHuYe2026}, define the reduced entropy currents $q=(1-1/\thot)/\tper$
and $k=(1+\sig/\tcold)/\tper$, so $\pp=q-r^2 k$. At
$\lambda=v_0^2$, the supporting line in their Eqs.~(23) and
(24) gives $H=q_0-\lambda k_0=\max(q-\lambda k)$, with subscript
0 denoting the optimal cycle. Applying the power loss relation
of Ref.~\cite{HolubecRyabov2016} to this auxiliary power gives
$B=1-(q-\lambda k)/H$. Equal engine powers imply
$q-q_0=r^2(k-k_0)$, so $(q-q_0)/q_0=r^2HB/[(\lambda-r^2)q_0]=
\mu B$ by Eq.~\eqref{eq:mu}, as in Eq.~\eqref{eq:losslaw}.

On the other stationary branch, $0<v<r$, $\pp(v)$ increases
from $-\infty$ to $\ps$. Substituting the root on this branch
for $v_0$ in Eqs.~\eqref{eq:mu} and~\eqref{eq:gap} gives
$\mu<0$ and a unique minimum. The extrema correspond to the two
input currents in Eq.~(29) of Ref.~\cite{ShengHuYe2026}.

\subsection{Dissipation dependence and limiting loads}\label{sec:asym}

By Eq.~\eqref{eq:sensitivity}, $\eta_{\max}(p)$ decreases
strictly with $p$, so its inverse gives the maximum load at any
$\eta^*\le\eta<\ec$ \cite{ZhaoGongTu2022,ZhaiYueSun2026}. To
isolate the effect of $\sig$, we differentiate $\pp(v_0)=p\ps$
at fixed $p,r$. Equation~\eqref{eq:deriv} gives
\begin{equation}
 \left.\frac{\partial\eta_{\max}}{\partial\sig}\right|_{p,r}
 =-\frac{r^2(1-v_0^2)\eta_{\max}}{\sqrt{\sig}(r+v_0)(1+b)G(v_0)}<0 .
 \label{eq:monos}
\end{equation}
At $p=1$ this follows directly from Eq.~\eqref{eq:max}.
For $\epsilon=\sqrt{1-p}$, the limits $\sig\to0^+$
and $\sig\to\infty$ in Eq.~\eqref{eq:pv} give
$v_0^2-r^2\to\ec\epsilon$ and
$1-r^2/v_0^2\to\ec\epsilon$, respectively.
Equation~\eqref{eq:etav} then yields the bounds proposed
in Eq.~(33) of Ref.~\cite{HolubecRyabov2016},
\begin{equation}
 \frac{\ec(1+\epsilon)}{2}\le\eta_{\max}(p)\le
 \frac{\ec(1+\epsilon)}{2-\ec(1-\epsilon)} .
 \label{eq:bounds}
\end{equation}
The inequalities are strict for $0<p\le1$ and finite
positive $\sig$. Individual cycles can fall below the
lower bound \cite{MaXuDongSun2018,Zhai2026}.

For $\sig=1$, the optimal times satisfy $\thot=\tcold+2$,
which gives
$\pp=\eta_{\max}(\ec-\eta_{\max})/[4(1-\eta_{\max})]$
\cite{ZhaoGongTu2022,YeHolubec2025}. The larger root
is Eq.~(34) of Ref.~\cite{ShengHuYe2026},
\begin{equation}
 \eta_{\max}=\frac{\ec+4\pp+\sqrt{(\ec+4\pp)^2-16\pp}}{2}.
 \label{eq:sym}
\end{equation}

At fixed $\sig>0$, increasing $v$ slightly above $r$ gives
a power loss quadratic in $v-r$ and a linear efficiency gain
\cite{HolubecRyabov2016}. Equation~\eqref{eq:pderiv} gives
$-\pp''(r)/(2\ps)=\eta'(r)/[r(\eta^*)^2]$ upon differentiation.
Expanding Eq.~\eqref{eq:front} at $r$ and at 1 yields, as
$p\to1^-$ and $p\to0^+$, respectively,
\begin{align}
 \frac{\eta_{\max}}{\eta^*}
 &=1+f\epsilon+\OO(\epsilon^2),\qquad
 f=\sqrt{r\eta'(r)},\label{eq:near}\\
 \eta_{\max}&=\ec-\frac{\ec r^2(1+\sqrt{\sig})^2}{4(1+b)^2}p+\OO(p^2).
 \label{eq:far}
\end{align}
The same $f$ follows from Eqs.~(48a) and (48b) of
Ref.~\cite{ShengHuYe2026}. On the entropy-current boundary
$q=g(k)$, the slope $g'(k(v))=v^2$ gives
$\pp'(v)=(v^2-r^2)k'(v)$. Hence
$g''(k^*)=4r^2/\pp''(r)$, and their coefficient
$(r^2/q^*)\sqrt{-2\ps/g''(k^*)}$ reduces to
$\sqrt{r\eta'(r)}$ using $q^*=\ps/\eta^*$.
Since $\eta_{\max}-\eta^*\sim\eta'(r)(v_0-r)$,
\begin{equation}
 v_0=r+\frac{r\eta^*}{f}\,\epsilon+\OO(\epsilon^2).
 \label{eq:asymv}
\end{equation}
Thus $\mu=f/(2\epsilon)+\OO(1)$ by Eq.~\eqref{eq:mu}.

\section{Time allocation at fixed power}\label{sec:timing}

\subsection{Feasibility and the longer cycle}\label{sec:feasibility}

As the slope factor grows near maximum power, the feasible range
narrows. To find this range, we vary the period at fixed
$t_c/t_h=v\sqrt{\sig}$ for any $v>0$. With $\tau=t_p/t_p^*$
and $\tper^*=2(1+b)^2/\ec$, Eq.~\eqref{eq:power} gives
\begin{equation}
 p=\frac{2\tau-K(v)}{\tau^2},\qquad
 K(v)=1+\frac{\sqrt{\sig}(v-r)^2}{(1+b)^2v}.
 \label{eq:fixed}
\end{equation}
The highest load at this allocation is $1/K(v)$,
attained at $\tau=K(v)$.
For $0<p\le1/K(v)$, the two periods are
\begin{equation}
 \tau_\pm(v,p)=\frac{1\pm\sqrt{1-pK(v)}}{p}.
 \label{eq:long}
\end{equation}
References~\cite{HolubecRyabov2016,YeHolubec2021} express these
branches in terms of the relative changes $p-1$ in power and
$\tau-1$ in period. The periods coincide at $pK(v)=1$.
Otherwise the longer cycle has higher efficiency because both
contacts last longer, raising $Q_h$ and lowering $Q_c$.
Inserting $\tau_\pm$ into Eq.~\eqref{eq:power} gives
\begin{subequations}\label{eq:benchmarks}
\begin{equation}
 \eta_\pm(v,p)=\frac{\ec p\tau_\pm^2}
 {2\tau_\pm-\ec(1+v\sqrt{\sig})/(1+b)^2}.
 \label{eq:feasible}
\end{equation}
For $0<p<1$, let $\mathcal F_p$ be the set of positive contact
times $(t_h,t_c)$ satisfying $P(t_h,t_c)=pP^*$. We compare
\begin{equation}
 \begin{aligned}
 \etafix(p)&=\max_{\substack{(t_h,t_c)\in\mathcal F_p\\t_c=b t_h}}
             \eta(t_h,t_c)=\eta_+(r,p),\\
 \eta_{\max}(p)&=\max_{(t_h,t_c)\in\mathcal F_p}
             \eta(t_h,t_c)=\eta_+(v_0,p).
 \end{aligned}
 \label{eq:optima}
\end{equation}
\end{subequations}
Only the first maximization imposes the maximum-power ratio
$t_c/t_h=b$, or equivalently $\alpha=\alpha^*$. Both use the longer
period whenever two periods are feasible. At $\alpha^*$,
$K(r)=1$ and $\tau_\pm=1/(1\mp\epsilon)$, so
$\eta_-<\eta^*<\eta_+$. The fixed-ratio optimum thus lengthens
both contacts by $\taufix=\tau_+(r,p)=1/(1-\epsilon)$.

Since $K(v)\ge1$, all feasible cycles satisfy
$\tau\ge1/(1+\epsilon)$ and hence
$\eta>\ww=\ec p\tau/2\ge\ec(1-\epsilon)/2$. The short
cycle at $\alpha^*$ approaches this infimum as
$\sig\to\infty$ \cite{MaXuDongSun2018,Zhai2026}.

To find the feasible range of $\alpha$, set
$a=\alpha/\alpha^*-1\in(-1,b)$. Substituting
$v=(b-a)/[(1+a)\sqrt{\sig}]$ into Eq.~\eqref{eq:fixed}
yields
\begin{equation}
 K(v)=1+\frac{a^2}{(1+a)(b-a)} .
 \label{eq:ka}
\end{equation}
The condition $pK(v)\le1$ \cite{HolubecRyabov2016} becomes
\begin{equation}
 a^2-(b-1)\epsilon^2a-b\epsilon^2\le0.
 \label{eq:window}
\end{equation}
For $0<p<1$ the roots satisfy $-1<a_-<0<a_+<b$, and
\begin{equation}
 1-pK(v)=\frac{(a_+-a)(a-a_-)}{(1+a)(b-a)},
 \label{eq:factor}
\end{equation}
where
\begin{equation}
 a_\pm=\frac{\epsilon}{2}
 \left[(b-1)\epsilon\pm\sqrt{4b+(b-1)^2\epsilon^2}\right].
 \label{eq:ends}
\end{equation}
The two branches meet at $\alpha_\pm=\alpha^*(1+a_\pm)$.
The feasible interval has width
\begin{equation}
 \Delta\alpha=\frac{a_+-a_-}{1+b}
 =\epsilon\sqrt{1-p\left(\frac{b-1}{b+1}\right)^2}.
 \label{eq:width}
\end{equation}
At fixed $b$, $\Delta\alpha=2\sqrt b\,\epsilon/(1+b)
+\OO(\epsilon^3)$ as $p\to1^-$.

To compare both efficiencies with $\eta^*$, we use
$p\tau_\pm^2=2\tau_\pm-K(v)$ in Eq.~\eqref{eq:feasible}
and $K(v)-1/(1+a)=ba/[(1+a)(b-a)]$. This gives
\begin{equation}
 \frac{\eta_\pm}{\eta^*}-1
 =\frac{2(b+r^2)[\tau_\pm-K(v)]-\dfrac{\ec ba}{(1+a)(b-a)}}
 {2(1+b)\tau_\pm-\ec/(1+a)} .
 \label{eq:edge}
\end{equation}
The denominator is $2(1+b)\tau_\pm Q_h/(T_h\Delta S)>0$.
At both endpoints $\tau_\pm=K(v)=1/p$, so the gain
is positive at $\alpha_-$ and negative at $\alpha_+$.

For the optimum at $0<p<1$, Eqs.~\eqref{eq:dur}
and~\eqref{eq:fixed} give
\begin{equation}
 p\tau-1=\frac{(v_0^2-r^2)(v_0+\sqrt{\sig})}
 {\ec v_0(1+v_0\sqrt{\sig})}>0 .
 \label{eq:interior}
\end{equation}
The maximum lies inside the feasible interval on the longer branch.
For the minimizing root in $(0,r)$ the sign reverses, placing the
minimum on the shorter branch.

The optima in Eq.~\eqref{eq:optima} necessarily differ in both
period and allocation. Since $v_0>r$, we have $\alpha_0<\alpha^*$
and $K(v_0)>1$. Equation~\eqref{eq:long} then gives
$1/p<t_{p,0}/t_p^*<\taufix$. Both optima lie on the
longer branch. Since $W=Pt_p$ and $Q_h=Pt_p/\eta$, the joint
optimum delivers less work per cycle but reduces the heat
absorbed per cycle by a larger fraction. Holding the period at $\taufix t_p^*$
while changing the allocation to any $v\ne r$ would lower the
load to $p-[K(v)-1]/\taufix^2$ by Eq.~\eqref{eq:fixed}.

\begin{figure*}[t]
 \centering
 \includegraphics[width=\textwidth]{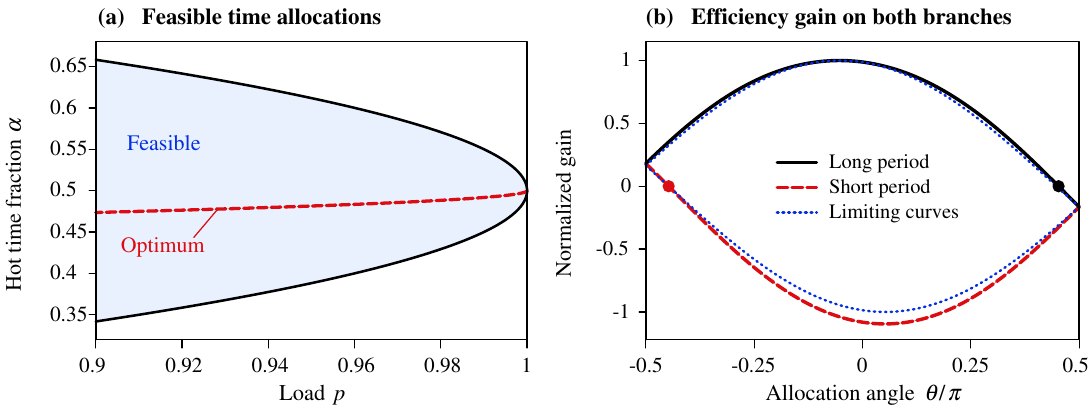}
 \caption{Time allocation for $\ec=0.5$ and $\sig=2$.
 (a) The shaded region contains the feasible hot time
 fractions at load $p$. Black curves give the endpoints
 $\alpha_\pm$ and the red dashed curve gives the optimum
 $\alpha_0$. (b) The normalized gain
 $(\eta_\pm-\eta^*)/(\eta_{\max}-\eta^*)$ at $p=0.9$
 versus $\theta/\pi$. At each allocation the period is chosen
 from Eq.~\eqref{eq:long} on the longer (black solid) or shorter
 (red dashed) branch. The red and black dots mark the zeros
 corresponding to $\alpha_1$ and $\alpha_2$, respectively.
 Blue dotted curves show the limiting profiles as $p\to1^-$.}
 \label{fig:timing}
\end{figure*}

Figure~\ref{fig:timing}(a) shows the feasible interval and
optimum for the engine in Sec.~\ref{sec:intro}. We computed
$\alpha_\pm$ from Eq.~\eqref{eq:ends} and $\alpha_0$ by
solving $\pp(v_0)=p\ps$ for $r<v_0<1$ below maximum power. At
maximum power the interval collapses to the optimal allocation. As
$p$ decreases, both optimal contact times increase but the hot
fraction decreases [Eqs.~\eqref{eq:dur} and~\eqref{eq:deriv}].
At $p=0.9$ the interval is $[0.3419,0.6581]$ and
$\alpha_0\simeq0.4736$. Using this allocation with the period
$\taufix t_p^*$ would give $P\simeq0.8987P^*$.

\subsection{Two thresholds for an efficiency gain}\label{sec:thresholds}

The longer cycle satisfies $\eta_+>\ww=\ec p\tau_+/2\ge\ec/2$
throughout the feasible interval, yet its gain over $\eta^*$
changes sign. Using $(1+a)(b-a)K(v)=b+(b-1)a$ in
Eq.~\eqref{eq:edge} and writing $\kappa=\ec b/[2(b+r^2)]$, we
find
\begin{subequations}\label{eq:thresholdset}
\begin{equation}
 \eta_\pm>\eta^*
 \enspace\Leftrightarrow\enspace
 \frac{\tau_\pm}{K(v)}-1>
 \frac{\kappa a}{b+(b-1)a}.
 \label{eq:cross}
\end{equation}
Inside the interval, $\tau_\pm/K=1/(1\mp\sqrt{1-pK})$. Thus
$\tau_\pm/K-1$ is negative on the shorter branch and positive on
the longer one. The threshold in Eq.~\eqref{eq:cross} increases
through zero at $a=0$. A crossing requires $a<0$ on the
shorter branch or $a>0$ on the longer one. On the respective
subintervals, $\tau_\pm/K-1$ decreases with $a$ by
Eq.~\eqref{eq:ka} and vanishes at the corresponding outer
endpoint. Each branch therefore crosses $\eta^*$ exactly once.
Equality in Eq.~\eqref{eq:cross} gives
\begin{equation}
 \tau=\frac{b+(b-1+\kappa)a}{(1+a)(b-a)} .
 \label{eq:crossperiod}
\end{equation}
Substituting this period into Eq.~\eqref{eq:fixed} gives
a single equation for both crossings,
\begin{equation}
 \epsilon^2=
 \frac{a^2[b+\kappa^2+(b-1+2\kappa)a]}
 {[b+(b-1+\kappa)a]^2}.
 \label{eq:crossinv}
\end{equation}
\end{subequations}
Since $0<\kappa<1/2$, the factor $b+(b-1+\kappa)a$ is positive
for $-1<a<b$. Within this range the negative root gives
$\alpha_1<\alpha^*$ on the shorter branch and the positive root
gives $\alpha_2>\alpha^*$ on the longer branch. Both branches
exceed $\eta^*$ below $\alpha_1$ and neither does so above
$\alpha_2$. Between the crossings, only the longer cycle exceeds
$\eta^*$.

\subsection{Gain profiles near maximum power}\label{sec:profiles}

As $p\to1^-$, the feasible interval shrinks. The period
difference contains the factor $\sqrt{(a_+-a)(a-a_-)}$
[Eqs.~\eqref{eq:long} and~\eqref{eq:factor}]. To remove the
square root and fix the endpoints, we introduce the angle
$\theta$ through
\begin{subequations}\label{eq:angular}
\begin{equation}
 a=\frac{a_++a_-}{2}+\frac{a_+-a_-}{2}\sin\theta,
 \qquad -\frac{\pi}{2}\le\theta\le\frac{\pi}{2}.
 \label{eq:angle}
\end{equation}
The square root above becomes $(a_+-a_-)\cos\theta/2$.
Equation~\eqref{eq:factor} therefore gives
\begin{equation}
 1-pK(v)=\frac{(a_+-a_-)^2\cos^2\theta}
 {4(1+a)(b-a)} .
 \label{eq:angleK}
\end{equation}
\end{subequations}
For a fixed engine, Eqs.~\eqref{eq:ends} and~\eqref{eq:angle}
give $a_+-a_-=2\epsilon\sqrt b+\OO(\epsilon^3)$ and
$a=\epsilon\sqrt b\sin\theta+\OO(\epsilon^2)$.
In Eq.~\eqref{eq:angleK}, the factor $(1+a)(b-a)$
tends uniformly to $b>0$. Since $\cos\theta\ge0$,
Eq.~\eqref{eq:long} yields
$\tau_\pm=1\pm\epsilon\cos\theta+\OO(\epsilon^2)$
even at the endpoints. Using $K(v)=1+\OO(\epsilon^2)$
in Eq.~\eqref{eq:edge} now gives
\begin{subequations}\label{eq:profiles}
\begin{equation}
 \frac{\eta_\pm}{\eta^*}=1+
 \epsilon\frac{\pm 2(b+r^2)\cos\theta-\ec\sqrt b\sin\theta}{G(r)}
 +\OO(\epsilon^2).
 \label{eq:angexp}
\end{equation}
The amplitude equals the optimal gain coefficient $f$ in
Eq.~\eqref{eq:near}. Equation~\eqref{eq:etaderiv} gives
\begin{equation}
 f=\frac{\sqrt{4(b+r^2)^2+b\ec^2}}{G(r)}
   =\sqrt{r\eta'(r)} .
 \label{eq:fexact}
\end{equation}
With $\theta_0=-\arctan(\kappa/\sqrt b)$, the coefficient
of $\epsilon$ in Eq.~\eqref{eq:angexp} is
$\pm f\cos(\theta\mp\theta_0)$. Dividing $\eta_\pm/\eta^*-1$
by $\eta_{\max}/\eta^*-1$ from Eq.~\eqref{eq:near} yields
\begin{equation}
 \frac{\eta_\pm(v,p)-\eta^*}{\eta_{\max}(p)-\eta^*}
 =\pm\cos(\theta\mp\theta_0)+\OO(\epsilon).
 \label{eq:profile}
\end{equation}
\end{subequations}
The expansion is uniform up to both endpoints. The optimal angle
tends to $\theta_0<0$, and the longer cycle retains at least half
the gain to leading order for $|\theta-\theta_0|\le\pi/3$.
Even on this branch, a change of order $\epsilon$ in allocation
with the period adjusted to maintain power can cost a finite
fraction of the gain.

To see why a quadratic approximation to the period can fail,
put $y=a/(\sqrt b\,\epsilon)$. For fixed $|y|<1$ the coefficient
of $\epsilon$ in $\eta_+/\eta^*-1$ is
$f[\cos\theta_0\sqrt{1-y^2}+y\sin\theta_0]$
by Eq.~\eqref{eq:angexp}. The approximation in
Eqs.~(21)--(23) of Ref.~\cite{HolubecRyabov2016} amounts to
replacing the radical by $1-y^2/2$. The resulting parabola
peaks at $y=\tan\theta_0$, giving
$f_2/f=(\cos\theta_0+1/\cos\theta_0)/2>1$ for the ratio of
the approximate to the exact peak height. The predicted peak
even lies outside the limiting feasible interval if
$\ec\sqrt b>2(b+r^2)$. At fixed nonzero $y$, every omitted
power of $y$ contributes at order $\epsilon$.

For Fig.~\ref{fig:timing}(b) at $p=0.9$, we used Brent's
method \cite{Brent1971} to solve $\eta_\pm=\eta^*$ on
$-\pi/2\le\theta\le\pi/2$ [Eqs.~\eqref{eq:feasible}
and~\eqref{eq:angle}]. To compare the zeros in
Fig.~\ref{fig:timing}(b) with the interval in
Fig.~\ref{fig:timing}(a), we use $b=1$ and hence
$\alpha=(1+\sqrt{0.1}\sin\theta)/2$. The zeros at
$\theta/\pi\simeq-0.4473$ and $0.4525$ give
$\alpha_1\simeq0.344$ and $\alpha_2\simeq0.6564$. The
relative width $(\alpha_2-\alpha_1)/\Delta\alpha$ equals half
the difference of the two sines. Using the unrounded roots gives
$98.76\%$ of the feasible interval.

\subsection{The cost of fixing the time ratio}\label{sec:share}

Fixing $\alpha=\alpha^*$ leaves a fraction $\cost(p)$ of the
optimal gain unrealized. Let $D_t$ and $D_\alpha$ be the period
and allocation terms in brackets in Eq.~\eqref{eq:losslaw} for
$t_p=\taufix t_p^*$ and $\alpha=\alpha^*$. Then
\begin{subequations}\label{eq:comparison}
\begin{equation}
 \cost(p)\equiv\frac{\eta_{\max}(p)-\etafix(p)}{\eta_{\max}(p)-\eta^*}
 =\frac{\mu\etafix(p)(D_t+D_\alpha)}{\eta_{\max}(p)-\eta^*}.
 \label{eq:cost}
\end{equation}
Both terms enter the cost. Proportional lengthening retains
the fraction $1-\cost(p)$.

For the engine in Sec.~\ref{sec:intro} at $p=0.9$, the unrounded
efficiencies give a gap of $8.933\times10^{-4}$, or $1.191\%$
of the gain over $\eta^*$. Why is the retained fraction of
$98.81\%$ so close to the relative width of $98.76\%$ in
$\alpha$ inferred from the zeros in Fig.~\ref{fig:timing}(b)?

In Eq.~\eqref{eq:profile} the two branches trace the unit circle
in coordinates $(\sin\theta,\pm\cos\theta)$. The limiting
normalized gain is the projection onto
$(\sin\theta_0,\cos\theta_0)$. At $\alpha^*$ the longer cycle
approaches the top of the circle, with projection $\cos\theta_0$.
The two zeros span the perpendicular diameter, whose horizontal
extent is $2\cos\theta_0$. Since $\alpha$ is affine in
$\sin\theta$, dividing by the full span of 2 gives the relative
width. The two fractions therefore have the same limit,
\begin{equation}
 \begin{gathered}
 \lim_{p\to1^-}\frac{\alpha_2-\alpha_1}{\Delta\alpha}
 =\lim_{p\to1^-}[1-\cost(p)]\\
 =\cos\theta_0
 =\frac{2(b+r^2)}{\sqrt{4(b+r^2)^2+b\ec^2}} .
 \end{gathered}
 \label{eq:share}
\end{equation}
\end{subequations}
\mainresult{Equations~\eqref{eq:profile} and~\eqref{eq:share}
constitute our second main result.}
For the engine in Fig.~\ref{fig:timing}(a), both
fractions tend to $6/\sqrt{37}\simeq98.64\%$.
Thus $\cost(p)$ can have a nonzero limit even though the
absolute efficiency difference vanishes.

Taking the square root of Eq.~\eqref{eq:crossinv} with the sign
of $a$ gives an analytic function of $a$ near zero with
derivative $\sqrt{b+\kappa^2}/b$. Its inverse at $-\epsilon$
and $+\epsilon$ gives the two crossing positions in $a$. Even
powers of $\epsilon$ cancel in their difference, leaving
$2b\epsilon/\sqrt{b+\kappa^2}+\OO(\epsilon^3)$. Dividing by
$a_+-a_-$ and using $\sqrt{b/(b+\kappa^2)}=\cos\theta_0$
gives
\begin{subequations}\label{eq:inference}
\begin{equation}
 \frac{\alpha_2-\alpha_1}{\Delta\alpha}
 =\cos\theta_0+\OO(1-p).
 \label{eq:middle}
\end{equation}
The limiting zeros are symmetric about $\sin\theta=0$,
so each outer interval occupies a limiting fraction
$(1-\cos\theta_0)/2$ of the full range.

For the same engine at $p=0.9$, Eqs.~\eqref{eq:excessheat}
and~\eqref{eq:excessentropy} give a heat input rate $0.2483\%$
above the minimum and an entropy production rate $0.8912\%$
above its minimum for the fixed-ratio cycle. The percentages
differ because $T_c\dot S_{\mathrm{irr},0}
=(\ec-\eta_{\max})\dot Q_{h,0}$. The fractional excess entropy
production rate is therefore $\ec/(\ec-\eta_{\max})$ times
the fractional excess heat input rate.
The allocation term accounts for
$D_\alpha/(D_t+D_\alpha)\simeq99.67\%$ of each excess
and the period term for the remaining $0.33\%$.
These shares also
partition the gap $\eta_{\max}-\etafix$, since both terms
carry the same factor $\mu\etafix$. Dividing the entire gap
by $\eta_{\max}-\eta^*$ gives $\cost(0.9)\simeq1.191\%$
[Eq.~\eqref{eq:cost}].

To determine the limiting shares, we evaluate
$a=(b-v_0\sqrt{\sig})/(1+v_0\sqrt{\sig})$ at the optimum.
Equations~\eqref{eq:max} and~\eqref{eq:asymv} give
$a=-b\ec\epsilon/[fG(r)]+\OO(\epsilon^2)$. Since
$fG(r)\sin\theta_0=-\ec\sqrt b$, we have
$(\alpha_0-\alpha^*)/\sqrt{\alpha^*(1-\alpha^*)}
=a/\sqrt b=\epsilon\sin\theta_0+\OO(\epsilon^2)$.
Equation~\eqref{eq:ka} gives
$K(v_0)=1+\epsilon^2\sin^2\theta_0+\OO(\epsilon^3)$. With
$p=1-\epsilon^2$, the longer branch of Eq.~\eqref{eq:long}
yields $t_{p,0}/t_p^*=1+\epsilon\cos\theta_0+\OO(\epsilon^2)$.

Proportional lengthening gives $\taufix=1/(1-\epsilon)$.
Hence $\taufix-t_{p,0}/t_p^*
=(1-\cos\theta_0)\epsilon+\OO(\epsilon^2)$.
The period difference is of first order in $\epsilon$ near
maximum power, even though the local response to a small
allocation change about $\alpha^*$ at fixed $0<p<1$ is
quadratic. The latter expansion is nonuniform as $p\to1^-$.
By Eqs.~\eqref{eq:long} and~\eqref{eq:ka}, the coefficient of
$a^2$ in $\taufix-\tau_+(v,p)$ is $1/(2b\epsilon)$.
The leading coefficients of $D_t$ and $D_\alpha$ at order
$\epsilon^2$ are $(1-\cos\theta_0)^2$ and $\sin^2\theta_0$.
Dividing by their sum $2(1-\cos\theta_0)$ gives the limiting
shares $(1-\cos\theta_0)/2$ and $(1+\cos\theta_0)/2$,
respectively.

The peak of the limiting profile in Eq.~\eqref{eq:profile} at
$\theta_0<0$ suggests an estimate of the optimal allocation. In
Eq.~\eqref{eq:angle} we replace $\sin\theta$ by
$-\sqrt{1-\cos^2\theta_0}$ and approximate $\cos\theta_0$ by
the relative width, obtaining
\begin{equation}
 \widehat\alpha=\frac{\alpha_++\alpha_-}{2}
 -\frac{1}{2}\sqrt{(\Delta\alpha)^2-(\alpha_2-\alpha_1)^2}.
 \label{eq:estimate}
\end{equation}
Applying $1-\sqrt{1-x^2}<x$ to the relative width
$0<x<1$ gives $0<\widehat\alpha-\alpha_-<
(\alpha_2-\alpha_1)/2$. Hence $\widehat\alpha<\alpha_2$.
Choosing the longer period in Eq.~\eqref{eq:long} at
$\widehat\alpha$ gives $\widehat\eta>\eta^*$ at every $0<p<1$.

To compare $\widehat\alpha$ with $\alpha_0$, note that the
feasible midpoint is $\alpha^*+\OO(\epsilon^2)$. By
Eq.~\eqref{eq:middle} the square root in
Eq.~\eqref{eq:estimate} divided by $\Delta\alpha$ tends to
$-\sin\theta_0>0$. Thus
\begin{equation}
 \widehat\alpha
 =\alpha^*+\frac{\sqrt b}{1+b}\epsilon\sin\theta_0
 +\OO(\epsilon^2).
 \label{eq:estimate-exp}
\end{equation}
The estimate agrees with $\alpha_0$ through first order. Since
$\alpha'(r)\ne0$, the inferred $v$ differs from $v_0$ by
$\OO(\epsilon^2)$. Between these values $K'(v)=\OO(\epsilon)$,
so $K(v)-K(v_0)=\OO(\epsilon^3)$. The expansion of $K(v_0)$
gives $\sqrt{1-pK(v)}=\epsilon[\cos\theta_0+\OO(\epsilon)]$. By
Eq.~\eqref{eq:long},
$\partial_v\tau_+=-K'(v)/(2\sqrt{1-pK(v)})=\OO(1)$, so the
period error is also $\OO(\epsilon^2)$. Both squared errors in
Eq.~\eqref{eq:losslaw} are $\OO(\epsilon^4)$. With
$\mu\sim f/(2\epsilon)$ and
$\eta_{\max}-\eta^*\sim\eta^*f\epsilon$, we obtain
\begin{equation}
 \begin{aligned}
  \eta_{\max}(p)-\widehat\eta&=\OO((1-p)^{3/2}),\\
  \frac{\eta_{\max}(p)-\widehat\eta}{\eta_{\max}(p)-\eta^*}&=\OO(1-p).
 \end{aligned}
 \label{eq:estimate-cost}
\end{equation}
\end{subequations}
For a fixed engine, the orders in Eq.~\eqref{eq:estimate-cost}
persist under errors of order $1-p$ in the four time fractions.
The square root in Eq.~\eqref{eq:estimate} vanishes at the same
rate as $\Delta\alpha$, so the derivatives remain bounded. At
$p=0.9$, the endpoints in Fig.~\ref{fig:timing}(a) and the
unrounded fractions from Fig.~\ref{fig:timing}(b) give
$\widehat\alpha\simeq0.4752$, compared with
$\alpha_0\simeq0.4736$. The efficiency loss is
\mbox{$3.302\times10^{-6}$}.

\begin{figure*}[t]
 \centering
 \includegraphics[width=\textwidth]{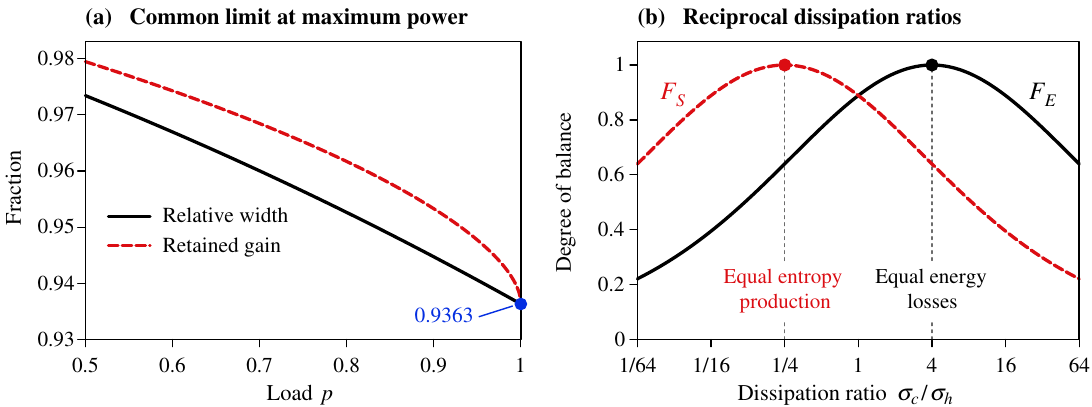}
 \caption{Time allocation and dissipation at $T_c/T_h=1/4$.
 (a) At $\sig=1/4$, the relative width between the crossings
 (black solid) and the fraction $1-\cost(p)$ of the optimal
 gain retained by proportional lengthening (red dashed)
 approach $8/\sqrt{73}\simeq0.9363$ (blue dot) as $p\to1^-$
 [Eq.~\eqref{eq:share}].
 (b) At maximum power the work-loss balance $F_E$ (black solid)
 peaks at unity for $\sig=4$ and the entropy-production balance
 $F_S$ (red dashed) peaks at unity for $\sig=1/4$.}
 \label{fig:reciprocal}
\end{figure*}

\subsection{Convergence of the retained fraction}\label{sec:corrections}

How quickly does the retained fraction approach the limit in
Eq.~\eqref{eq:share}? For the relative width, the first
possible correction is of order $\epsilon^2$
[Eq.~\eqref{eq:middle}]. For the retained fraction we need
the ratio of two gains. Setting $a=0$ in Eq.~\eqref{eq:edge}
gives the gain at the fixed time ratio \cite{HolubecRyabov2016},
\begin{equation}
 \frac{\etafix(p)}{\eta^*}-1
 =\frac{2(b+r^2)\epsilon}{G(r)+\ec\epsilon}.
 \label{eq:periodgain}
\end{equation}
Like the optimal gain in Eq.~\eqref{eq:near}, this gain is
linear in $\epsilon$ to leading order. We therefore need both
gains through second order to determine the linear correction
to their ratio. For $v>r$, let
\mbox{$J(v)=(v-r)/\sqrt{1-\pp(v)/\ps}$}. Since $\pp'(r)=0$ and
$\pp''(r)<0$, $J$ extends analytically to $J(r)=r\eta^*/f$
[Eq.~\eqref{eq:asymv}]. Near maximum power, Lagrange inversion
\cite{Gessel2016} of $v_0-r=\epsilon J(v_0)$ yields
\begin{equation}
 \frac{\eta_{\max}}{\eta^*}-1=\sum_{n\ge1}g_n\epsilon^n,\quad
 g_n=\frac{(\eta' J^n)^{(n-1)}(r)}{n!\eta^*}.
 \label{eq:gaincoeff}
\end{equation}
Here $g_1=f$. Writing $\zeta=\ec/G(r)$ and using
$J'(r)/J(r)=-\pp^{(3)}(r)/[6\pp''(r)]$ in the second coefficient,
we obtain from Eq.~\eqref{eq:front}
\begin{equation}
 \begin{aligned}
 g_2&=\frac{r\eta^*}{2}
 \left[\frac{\eta''(r)}{\eta'(r)}
 -\frac{\pp^{(3)}(r)}{3\pp''(r)}\right]\\
 &=f^2+\zeta-1-\frac{b\zeta(1-f^2)}{2f^2}.
 \end{aligned}
 \label{eq:g2closed}
\end{equation}
Dividing the gain $(1-\zeta)\epsilon/(1+\zeta\epsilon)$ in
Eq.~\eqref{eq:periodgain} by the series in Eq.~\eqref{eq:gaincoeff}
gives $R_1=-\cos\theta_0(\zeta+g_2/f)$ as the coefficient of
$\epsilon$. Using $f\cos\theta_0=1-\zeta$,
$\eta^*=(1+b)\zeta$, and $1-f^2=\zeta(2-\eta^*)$ gives
\begin{subequations}\label{eq:gaincor}
\begin{equation}
 \begin{gathered}
 1-\cost(p)=\frac{\etafix(p)-\eta^*}{\eta_{\max}(p)-\eta^*}
 =\cos\theta_0+R_1\epsilon+\OO(\epsilon^2),\\
 \begin{aligned}
 R_1={}&\frac{\cos\theta_0(1-\cos\theta_0)(1+f)}{2f^2}\\
 &{}\times\big[(1-f)(1+2f)-\eta^*\big].
 \end{aligned}
 \end{gathered}
 \label{eq:sharecorr}
\end{equation}
Since $0<\cos\theta_0<1$ and $f>0$,
\begin{equation}
 R_1=0\quad\Longleftrightarrow\quad
 \eta^*=(1-f)(1+2f).
 \label{eq:cancel}
\end{equation}
\end{subequations}
For $R_1\ne0$ the relative width converges faster than the
retained fraction [Eq.~\eqref{eq:middle}]. In
Fig.~\ref{fig:reciprocal}(a), $\sig=r^2=1/4$ gives the common
limit $8/\sqrt{73}$. We solved Eq.~\eqref{eq:crossinv} on
$[a_-,0]$ and $[0,a_+]$ at $p=1-(j/100)^2/2$ for
$j=1,\ldots,100$ and used Eq.~\eqref{eq:share} at $p=1$.

The sign of $R_1$ sets the initial trend of $1-\cost(p)$ as
power falls. At $\ec=1/2$ and $\sig=8$, $R_1<0$. The retained
fraction first decreases, then tends to one [Eqs.~\eqref{eq:far}
and~\eqref{eq:periodgain}]. Thus $\cost(p)$ reaches its maximum
at an intermediate load for this engine.

For each temperature ratio there is exactly one dissipation
ratio at which the square-root correction vanishes.
Equation~\eqref{eq:cancel} gives $\zeta=(1-f^2)/(2f^2-f+1)$.
With $s=1/f-1>0$, $b\zeta^2=f^2-(1-\zeta)^2$ and
$r^2=1-2(1+b)\zeta/(1+\zeta)$ yield
\begin{equation}
 \begin{aligned}
 b&=\frac{4}{(1+s)^2(2+s)},\\
 r^2&=\frac{2-5s-s^3}{(1+s)^2(2+3s+2s^2)} .
 \end{aligned}
 \label{eq:cancellocus}
\end{equation}
As $s$ increases from zero to the positive root of $s^3+5s=2$,
the numerator of $r^2$ decreases to zero while the denominator
increases. Hence $r^2$ decreases strictly from 1 to 0, selecting
one $\sig=b^2/r^2$ per temperature ratio.

On this curve the retained fraction can approach the common
limit more closely than the relative width. Denote their
respective coefficients of $\epsilon^2$ by $R_2$ and $W_2$.
Since $g_2/f=-\zeta$, division to the next order gives
$R_2=\cos\theta_0(\zeta^2-g_3/f)$. For the width, write
Eq.~\eqref{eq:crossinv} as $a=\pm\epsilon\Phi(a)$, where
\begin{equation}
 \Phi(a)=\frac{b+(b-1+\kappa)a}
 {\sqrt{b+\kappa^2+(b-1+2\kappa)a}} .
 \label{eq:crosskernel}
\end{equation}
Subtracting the two inverse series cancels the even powers.
Lagrange inversion through cubic order and division by the
width in Eq.~\eqref{eq:width} give
\begin{equation}
 W_2=\frac{(\Phi^3)''(0)}{6\sqrt b}
 -\cos\theta_0\,\frac{(b-1)^2}{8b}.
 \label{eq:widthsecond}
\end{equation}
For example, at $s=1/20$ in Eq.~\eqref{eq:cancellocus},
substitution gives $0.002430<R_2<0.002432$ and
$0.002490<W_2<0.002492$. Thus $W_2>R_2>0$ and the retained
fraction lies closer to $\cos\theta_0$ for sufficiently
small positive power losses.

\subsection{Reciprocal dissipation ratios}\label{sec:reciprocal}

Near maximum power, using $\widehat\alpha$ with its longer
period reduces the efficiency loss from order $\epsilon$ to
$\OO(\epsilon^3)$ [Eq.~\eqref{eq:estimate-cost}]. At low
power the same estimate can be less efficient than proportional
lengthening. To determine when this happens, we first locate
the two crossings as $p\downarrow0$. On the contour
$\eta=\eta^*$, Eq.~\eqref{eq:crossinv} gives
\begin{equation}
 p=\frac{(1+a)(b-a)[b+(b-1+2\kappa)a]}
 {[b+(b-1+\kappa)a]^2}.
 \label{eq:lowcontour}
\end{equation}
Since $0<\kappa<1/2$, both bracketed factors are positive on
$[-1,b]$. The crossings therefore approach the simple zeros at
$-1$ and $b$. Expanding there and comparing with
Eq.~\eqref{eq:ends} gives $\alpha_1=\OO(p)$, $\alpha_-=\OO(p)$, and
\begin{equation}
 \alpha_+-\alpha_2=
 \frac{b\kappa^2p}{(1+b)^2(b+2\kappa)}+\OO(p^2).
 \label{eq:lowends}
\end{equation}
Both widths in Eq.~\eqref{eq:estimate} tend to one, and their
difference is $\Theta(p)$. Since the feasible midpoint is
$1/2+\OO(p)$, it follows that
$1/2-\widehat\alpha=\Theta(\sqrt p)$.

Expanding Eq.~\eqref{eq:feasible} as $p\downarrow0$ at fixed allocation,
uniformly on compact subintervals of $0<\alpha<1$, gives
\begin{equation}
 \eta_+(v,p)=\ec-\frac{\ec p}{4(1+b)^2}
 \left(\frac{r^2}{\alpha}+\frac{b^2}{1-\alpha}\right)
 +\OO(p^2).
 \label{eq:lowfixed}
\end{equation}
Comparing Eq.~\eqref{eq:lowfixed} at $\widehat\alpha$ and $\alpha^*$
gives
\begin{equation}
 \widehat\eta-\etafix(p)
 =\frac{\ec(1-b)(b-r^2)}{4(1+b)^2}p+\OO(p^{3/2}).
 \label{eq:lowdiff}
\end{equation}
At $b=1$ and $b=r^2$ the linear term vanishes. The derivative
of the parenthetical factor in Eq.~\eqref{eq:lowfixed} at
$1/2$ is $4(b^2-r^2)$. The negative shift in $\alpha$ gives
a positive term of order $p^{3/2}$ at $b=1$ and a negative one
at $b=r^2$. Hence $\widehat\eta>\etafix(p)$ at sufficiently
low power precisely for $r^2<\sig\le1/r^2$. For the engine in
Fig.~\ref{fig:reciprocal}(a), at the excluded lower endpoint,
$\widehat\eta-\etafix(p)$ is $0.002601$ at $p=0.9$ and
$-0.0008553$ at $p=0.5$.

To interpret these boundary ratios, compare the entropy produced and
work lost on each isotherm at maximum power. For isotherm $i$
these are $\Delta S_{\mathrm{irr},i}^*=\sigma_i/t_i^*$ and
$W_{\mathrm{diss},i}^*=T_i\Delta S_{\mathrm{irr},i}^*$.
Equations~\eqref{eq:heat} and~\eqref{eq:times} give
\begin{equation}
 \frac{W_{\mathrm{diss},c}^*}{W_{\mathrm{diss},h}^*}=b,\qquad
 \frac{\Delta S_{\mathrm{irr},c}^*}{\Delta S_{\mathrm{irr},h}^*}=\frac{b}{r^2}.
 \label{eq:balances}
\end{equation}
These ratios determine the feasible width and the limiting value
of $\cost(p)$ through the same function
[Eqs.~\eqref{eq:width} and~\eqref{eq:share}],
\begin{equation}
 \begin{aligned}
 \left(\frac{\Delta\alpha}{\epsilon}\right)^2
 &=1-p+4p\,\frac{b}{(1+b)^2},\\
 \tan^2\theta_0
 &=\frac{\ec^2}{4r^2}\,\frac{b/r^2}{(1+b/r^2)^2}.
 \end{aligned}
 \label{eq:balanceform}
\end{equation}
For positive arguments, $x/(1+x)^2$ peaks at $x=1$. At fixed
temperatures, $\Delta\alpha$ is widest for equal work losses
($b=1$) at every $0<p<1$. The limiting cost
$\lim_{p\to1^-}\cost(p)=1-\cos\theta_0$ increases with
$\tan^2\theta_0$ and peaks at equal entropy production
($b=r^2$). Since $\sig=b^2/r^2$, the maximizing ratios are
reciprocals,
\begin{equation}
 \begin{aligned}
 \underset{\sig>0}{\operatorname{arg\,max}}\;\Delta\alpha
 &=\frac{1}{r^2}=\frac{T_h}{T_c},\\
 \underset{\sig>0}{\operatorname{arg\,max}}\;(1-\cos\theta_0)
 &=r^2=\frac{T_c}{T_h}.
 \end{aligned}
 \label{eq:reciprocal}
\end{equation}
Dividing $x/(1+x)^2$ by its maximum gives
$4x/(1+x)^2=1-[(1-x)/(1+x)]^2$. For the ratios in
Eq.~\eqref{eq:balances} this yields the balance measures in
Fig.~\ref{fig:reciprocal}(b),
\begin{subequations}\label{eq:balance}
\begin{align}
 &\begin{aligned}
 F_E(\sig)
 &=1-\left(\frac{W_{\mathrm{diss},h}^*-W_{\mathrm{diss},c}^*}
 {W_{\mathrm{diss},h}^*+W_{\mathrm{diss},c}^*}\right)^2
 \\
 &=\frac{4b}{(1+b)^2}
 =\frac{(\Delta\alpha)^2-(1-p)^2}{p(1-p)},
 \end{aligned}
 \label{eq:energybalance}\\
 &\begin{aligned}
 F_S(\sig)
 &=1-\left(\frac{\Delta S_{\mathrm{irr},h}^*-\Delta S_{\mathrm{irr},c}^*}
 {\Delta S_{\mathrm{irr},h}^*+\Delta S_{\mathrm{irr},c}^*}\right)^2
 \\
 &=\frac{4(b/r^2)}{(1+b/r^2)^2}
 =\frac{16r^2}{\ec^2}\tan^2\theta_0\\
 &=F_E(1/\sig).
 \end{aligned}
 \label{eq:entropybalance}
\end{align}
\end{subequations}
Each measure tends to zero when one isotherm dominates and equals
one at balance. Inverting $\sig$ maps $b$ to $r^2/b$ and
exchanges $F_E$ and $F_S$ by the symmetry $x\mapsto1/x$.
The curves thus mirror each other about $\sig=1$ on a logarithmic
axis. The grid $\sig=4^{j/40}$, $j=-120,\ldots,120$, in
Fig.~\ref{fig:reciprocal}(b) pairs each ratio with its
reciprocal.

\subsection{A sharp bound on the fraction forgone}\label{sec:allloads}

For a given engine, $\cost(p)$ can peak at an intermediate load.
The largest value of $1-\cos\theta_0$ over $\sig$ in
Eq.~\eqref{eq:reciprocal} nevertheless bounds $\cost(p)$ for
every $0<p<1$ and $\sig>0$. At fixed reservoir temperatures,
\begin{equation}
 0<\cost(p)=\frac{\eta_{\max}(p)-\etafix(p)}{\eta_{\max}(p)-\eta^*}
 <1-\frac{4r}{\sqrt{16r^2+\ec^2}} .
 \label{eq:allloads}
\end{equation}
\mainresult{The sharp bound~\eqref{eq:allloads} is our
third main result.} Uniqueness and $v_0>r$ give the lower bound.

To prove the upper bound, we ask how far the power must fall
for proportional lengthening to match $\eta_{\max}(p)$.
Since $\etafix(p)<\eta_{\max}(p)<\ec$, Eq.~\eqref{eq:periodgain}
gives a unique $\epsilon<\delta<1$ with
$\etafix(1-\delta^2)=\eta_{\max}(p)$. The lower load serves
only to match efficiencies. At the optimum $v=v_0$, let
$w=1-\eta_{\max}(p)$, $x=\sqrt{\tcold(v)/\thot(v)}$, and
$\xi_i=1-\tilde t_i^*/\tilde t_i(v)$ for $i=h,c$.
Completing the squares in Eq.~\eqref{eq:power} gives the first
identity below. The second follows by evaluating the common
efficiency condition $w/\thot+b^2/\tcold=\ec-\eta_{\max}(p)$
at the optimal times and at $\tilde t_i^*/(1-\delta)$,
\begin{equation}
 \epsilon^2=\frac{\xi_h^2+x^2\xi_c^2}{1+x^2},\qquad
 \delta=\frac{w\xi_h+b\xi_c}{w+b}.
 \label{eq:match}
\end{equation}
Equation~\eqref{eq:periodgain} now gives the retained fraction
at the original load $p$,
\begin{equation}
 1-\cost(p)=\frac{\epsilon}{\delta}
 \frac{G(r)+\ec\delta}{G(r)+\ec\epsilon}
 >\frac{\epsilon}{\delta}.
 \label{eq:retained}
\end{equation}
Let $d=wx^2/b$ and $\rho=r/v$. Applying Cauchy--Schwarz to
$(\xi_h,x\xi_c)$ and $(w,b/x)$ in Eq.~\eqref{eq:match} yields
\begin{equation}
 \frac{\delta^2}{\epsilon^2}
 \le\frac{(1+x^2)(w^2+b^2/x^2)}{(w+b)^2}
 =1+\left[\frac{x(1-d)}{x^2+d}\right]^2.
 \label{eq:cs}
\end{equation}
Since $x^2=v\sqrt{\sig}$, Eq.~\eqref{eq:etav} gives
$\rho-d=\rho(1-v^2)(1+x^2)/(1+v^2+2x^2)>0$.
Thus $0<d<\rho<1$. Splitting $1-d$ into $1-\rho$ and
$\rho-d$ and completing the squares gives
\begin{equation}
 \begin{aligned}
 &\ec(x^2+d)-4rx(1-d)\\
 &\quad=(1-\rho)(x-r)^2+(\rho-d)(v-r)^2\\
 &\qquad+\rho(1+\rho-2d)(x-v)^2\\
 &\qquad+\frac{\rho(1-\rho)x^2(1-v^2)^2}{1+v^2+2x^2}>0 .
 \end{aligned}
 \label{eq:cert}
\end{equation}
Hence $0<x(1-d)/(x^2+d)<\ec/(4r)$. Combining this inequality
with Eqs.~\eqref{eq:retained} and~\eqref{eq:cs} proves the
upper bound in Eq.~\eqref{eq:allloads}.

At $\sig=r^2$, $\cost(p)$ approaches the bound
as $p\to1^-$ [Eqs.~\eqref{eq:share}
and~\eqref{eq:reciprocal}]. Near equilibrium the bound is
$\ec^2/32+\OO(\ec^3)$ uniformly in load and dissipation ratio.
For $T_c/T_h=1/2$, proportional lengthening thus retains more
than $98.47\%$ of the optimal gain for every positive dissipation
ratio and every $0<p<1$. The bound applies to the combined
loss in Eq.~\eqref{eq:cost} relative to the full gain. The
ratio $D_\alpha/(D_t+D_\alpha)$ can be close to unity even
when $\cost(p)$ is small.

\section{Convergence of the power series}\label{sec:convergence}

\subsection{Cold contact time}

With the rational parameterization of Sec.~\ref{sec:parameterization},
the optimal allocation follows by inverting $\pp(v)$ on $r<v<1$.
We expand power about its maximum and invert the approximations
in Sec.~\ref{sec:inverse}. The expansion variable,
indicated by a subscript on $\pp$, sets the range of convergence.
For the cold contact time, Eq.~\eqref{eq:conic} fixes $\thot$
and gives
\begin{equation}
 \pp_{\tcold}(\tcold)
 =\frac{\ec-1/\thot-b^2/\tcold}{\thot+\tcold}.
 \label{eq:px}
\end{equation}
For $\operatorname{Re}\tcold\ge0$, the radicand in
Eq.~\eqref{eq:conic} has imaginary part
$2\operatorname{Im}(\tcold)[1+\operatorname{Re}(\tcold)/\sig]$. It
is real only on the nonnegative real axis, where it is positive. The
physical square-root branch gives $\operatorname{Re}\thot>0$. The
only pole in this half-plane is at the origin, where
\begin{equation}
 \pp_{\tcold}(\tcold)=-\frac{b^2}{2\tcold}+\OO(1).
 \label{eq:polex}
\end{equation}
The Taylor series about $\tcold^*$ has radius $\tcold^*$. At
$2\tcold^*$ the pole contributes alternating terms of constant
magnitude while the regular part converges. The series thus covers
only $\tcold^*\le\tcold<2\tcold^*$ on the optimal branch.

\subsection{Hot time fraction}\label{sec:z}

\begin{figure*}[t]
 \centering
 \includegraphics[width=\textwidth]{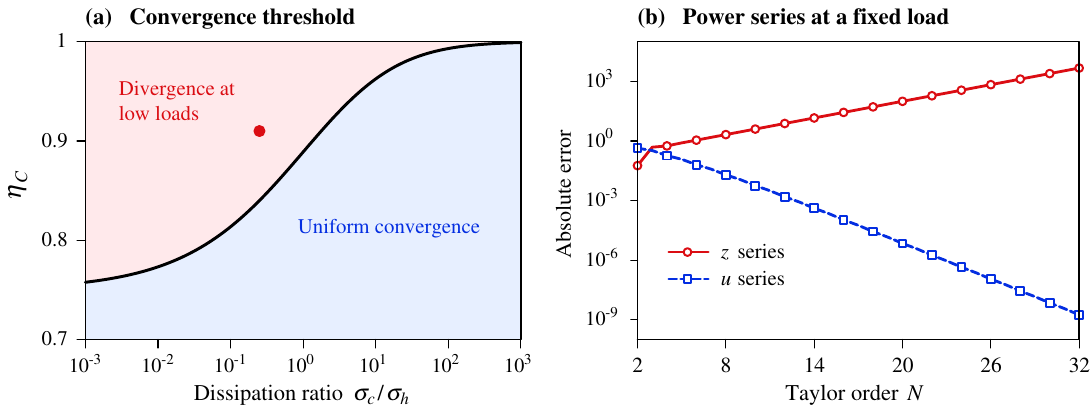}
 \caption{Convergence along the optimal branch.
 (a) The $z$ series converges uniformly on $[0,1]$ below
 the curve in Eq.~\eqref{eq:threshold} and diverges at
 low loads above it. On the curve it diverges only at $z=1$.
 The red dot marks $\sig=0.25$ and $\ec=0.91$.
 (b) Absolute truncation errors in $\pp/\ps$ for this
 engine at order $N$ for $z$ (red circles) and $u$ (blue squares).
 At $v=0.9$ ($p\simeq0.2428$), $z\simeq0.8867>R_z=9/14$
 and $u=13/14<R_u=13/7$.}
 \label{fig:convergence}
\end{figure*}

The cold contact time diverges as $p\to0$, but the hot time
fraction remains bounded. As $v$ increases from $r$ to 1, this
fraction decreases by
\begin{equation}
 \alpha^*-\alpha=\frac{\sqrt{\sig}(v-r)}
 {(1+b)(1+v\sqrt{\sig})}.
 \label{eq:displacement}
\end{equation}
Normalizing by the full displacement gives
\begin{equation}
 z=\frac{\alpha^*-\alpha}{\alpha^*-1/(1+\sqrt{\sig})}
   =\frac{(1+\sqrt{\sig})(v-r)}{(1-r)(1+v\sqrt{\sig})}.
 \label{eq:z}
\end{equation}
The variable $z$ runs from 0 at maximum power to 1
at zero power. Inverting Eq.~\eqref{eq:z} gives
\begin{equation}
 v=r\frac{1+Az}{1-bAz},\qquad
 A=\frac{1-r}{r(1+\sqrt{\sig})}.
 \label{eq:inverse}
\end{equation}
Since $a=-bAz$, a series in $z$ expands power in the hot time
fraction along the optimal branch. Earlier work expanded the period
or the efficiency derivative at fixed power
\cite{HolubecRyabov2016,YeHolubec2021}. Polynomial division in
Eq.~\eqref{eq:pv} gives
\begin{equation}
\begin{split}
 \pp_z(z)&=\ps+d_2z^2+d_3z^3\\
 &\quad-\frac{1+b}{4}(Az)^4\left[
 \frac{b}{1+Az}+\frac{r^4}{1-bAz}\right],
\end{split}
 \label{eq:division}
\end{equation}
\begin{align}
 d_2&=-\ps\left[\frac{A(1+b)f}{\eta^*}\right]^2,\label{eq:d2}\\
 d_3&=-\ps-d_2+\frac{(1-r)^4(\sqrt{\sig}+r^2)}{4(1+\sqrt{\sig})^3r^2}.
 \label{eq:coeff}
\end{align}
The coefficients follow from $\pp'(r)=0$,
$2d_2=\pp''(r)[rA(1+b)]^2$, and $\pp_z(1)=0$. For the Taylor
polynomial $S_N$ about zero and $N\ge3$, the finite geometric
sum gives the exact remainder
\begin{equation}
 \pp_z-S_N=-\frac{b(1+b)}{4}(Az)^{N+1}
 \left[\frac{(-1)^{N+1}}{1+Az}
 +\frac{r^4 b^{N-4}}{1-bAz}\right].
 \label{eq:tail}
\end{equation}
The simple poles at $-1/A$ and $1/(bA)$ give the radius
\begin{equation}
 R_z=\frac{1}{A\max(1,b)}
     =\frac{1+\sqrt{\sig}}{1-r}\min(r,1/\sqrt{\sig}).
 \label{eq:rz}
\end{equation}
Since $bA<1$, convergence for every positive load
holds exactly when $A\le1$, or
\begin{equation}
 \frac{T_c}{T_h}\ge\frac{1}{(2+\sqrt{\sig})^2}
 \ \Longleftrightarrow\ 
 \ec\le 1-\frac1{(2+\sqrt{\sig})^2}.
 \label{eq:threshold}
\end{equation}
Figure~\ref{fig:convergence}(a) shows uniform convergence on
$[0,1]$ below the boundary and divergence at low loads above it.
For $A\ge1$ the pole at $-1/A$ produces nondecaying
alternating terms at $z=1/A$. On the boundary this occurs only at
zero load.

\subsection{Contact time ratio}\label{sec:u}

To place the poles at $v=0$ and $v=\infty$ equally far from
the expansion point in the new variable, we map $r\le v\le1$ onto
$0\le u\le1$ by
\begin{equation}
 u=\frac{1+r}{1-r}\frac{v-r}{v+r},\quad
 v=r\frac{1+r+(1-r)u}{1+r-(1-r)u}.
 \label{eq:u}
\end{equation}
Here $(v-r)/(v+r)$ is the difference between the actual and
maximum-power time ratios divided by their sum. Canceling $G(v)$
in Eq.~\eqref{eq:pv} leaves simple poles at $v=0$ and
$\infty$, which map to $u=\mp(1+r)/(1-r)$. The only other
possible pole, $v=-1/\sqrt{\sig}$, maps to $1/\gamma$
(infinity for $\gamma=0$), where
\begin{equation}
 \gamma=\frac{(1-r)(1-b)}{(1+r)(1+b)},\qquad
 |\gamma|<\frac{1-r}{1+r} .\label{eq:gamma}
\end{equation}
Thus the radius for power is
\begin{equation}
 R_u=\frac{1+r}{1-r}>1 . \label{eq:ru}
\end{equation}
Efficiency has the same radius. Its pole at $v=0$
persists, while the roots of $G$ lie in the left
half-plane, where $|v-r|>|v+r|$. Both series converge
absolutely and uniformly on $[0,1]$ for each engine.

Of the real fractional linear maps taking $r$ to 0 and 1 to 1
without a pole on $[r,1]$, $u$ uniquely maximizes the
convergence radius for power. The general map is
\begin{equation}
 y_\ell(v)=\frac{(1+\ell)(v-r)}{(1-r)(v+\ell)}
 \label{eq:mobius}
\end{equation}
with $\ell\notin[-1,-r]$, including the affine limit
$\ell\to\infty$. The images of $v=0,\infty$ bound the radius
of the power series in this variable about zero,
\begin{equation}
 R_{y_\ell}\le\frac{|1+\ell|}{(1-r)\max(1,|\ell|/r)}
 \le\frac{1+r}{1-r}.
 \label{eq:optimal}
\end{equation}
Using $|1+\ell|\le1+|\ell|$ separately for $|\ell|\le r$
and $|\ell|\ge r$ gives the last bound, attained only at
$\ell=r$.
The variable $z$ corresponds to $\ell=1/\sqrt{\sig}$
and is optimal only for $b=1$.

For the point in Fig.~\ref{fig:convergence}(a), $v=0.9$ gives
$z>R_z$ and $u<R_u$. Figure~\ref{fig:convergence}(b)
compares the series at $p=\pp(0.9)/\ps\simeq0.2428$
[Eq.~\eqref{eq:pv}]. For $z$ we used direct subtraction at
$N=2$ and the absolute remainder in Eq.~\eqref{eq:tail}
divided by $\ps$ for $3\le N\le32$. For the $u$ series
we matched powers of $u$ through order 32 in the rational
function from Eqs.~\eqref{eq:pv} and~\eqref{eq:u} and
compared each normalized partial sum with $p$. At order 32 the
errors are $4.704\times10^3$ for $z$ and
$1.745\times10^{-9}$ for $u$.

\section{Inversion at prescribed power}\label{sec:inverse}

\subsection{Polynomial bounds}\label{sec:bounds}

Uniform convergence in $u$ does not guarantee that each
truncation has a unique inverse. We use monotone polynomials to
bracket $u(v_0)$ and hence $\eta_{\max}(p)$. For
$p_u(u)=\pp(v(u))/\ps$, Eqs.~\eqref{eq:pv} and~\eqref{eq:u}
imply that
\begin{equation}
 (1-u^2/R_u^2)(1-\gamma u)^3p_u(u)
 \label{eq:numerator}
\end{equation}
is a polynomial of degree at most five. For any positive
integer $m$, the product
\begin{equation}
 \mathcal P_m(u)=p_u(u)[1-(u/R_u)^{2m}][1-(\gamma u)^{2m}]^3
 \label{eq:poly}
\end{equation}
cancels the same denominators and agrees with $p_u$
through order $2m-1$. Its two additional factors are
positive and nonincreasing on $[0,1]$. Thus $\mathcal P_m$
decreases strictly from 1 to 0 and satisfies
\begin{equation}
 c_m p_u\le \mathcal P_m\le p_u,\qquad
 c_m=(1-R_u^{-2m})(1-\gamma^{2m})^3 .
 \label{eq:cm}
\end{equation}
Since $p_u(u(v_0))=p$, inverting Eq.~\eqref{eq:cm} gives
\begin{equation}
 \mathcal P_m^{-1}(p)\le u(v_0)\le \mathcal P_m^{-1}(c_m p).
 \label{eq:bracket}
\end{equation}
Evaluating the increasing function $\eta(v(u))$ at these
endpoints bounds $\eta_{\max}(p)$. The corresponding loads lie
between $c_m p$ and $\min(1,p/c_m)$. Defining
$\eta_{\max}(0)=\ec$ by continuity [Eq.~\eqref{eq:far}] makes
$\eta_{\max}$ uniformly continuous on $[0,1]$. Thus
$c_m\to1$ ensures uniform convergence of the bounds. For the
engine in Fig.~\ref{fig:convergence}(a) at $p=0.5$ and
$m=8$, they differ by $1.845\times10^{-6}$ and both round to
$0.8853$.

\subsection{Uniqueness and bias of the quartic inverse}\label{sec:quartic}

For a fixed-degree approximation we switch from $u$ to the hot
time fraction. The quartic in $z$ has a unique physical inverse
even where the full series diverges. Expanding
Eq.~\eqref{eq:division} gives
\begin{align}
 S_4(z)&=\ps+d_2z^2+d_3z^3+d_4z^4,\label{eq:s4}\\
 d_4&=-\frac{1+b}{4}(b+r^4)A^4.
 \label{eq:quartic}
\end{align}
By Eq.~\eqref{eq:tail}, its remainder
$\mathcal R_4=\pp_z-S_4$ is
\begin{equation}
 \mathcal R_4(z)=\frac{b(1+b)}{4}(Az)^5
 \left(\frac{1}{1+Az}-\frac{r^4}{1-bAz}\right).
 \label{eq:r4}
\end{equation}
Since $1-bAz\ge r(1+Az)$ for $0\le z\le1$, dividing
$\mathcal R_4'(z)$ by $b(1+b)A^5z^4/4$ for $z>0$ gives
\begin{equation}
 \frac{5+4Az}{(1+Az)^2}-r^4\frac{5-4bAz}{(1-bAz)^2}
 \ \ge\ \frac{5(1-r^2)}{(1+Az)^2}>0.
 \label{eq:r4prime}
\end{equation}
The remainder increases from zero to
\begin{equation}
 \mathcal R_4(1)=\frac{\sqrt{\sig}(1-r)^6(1+r+r^2)}{4r^3(1+\sqrt{\sig})^4}.
 \label{eq:maxerr}
\end{equation}
Thus $S_4=\pp_z-\mathcal R_4$ decreases strictly from
$\ps$ to $-\mathcal R_4(1)$, even for $R_z<1$.
For every $0<p<1$, the equation
\begin{equation}
 S_4(z_4)=p\ps \label{eq:invert4}
\end{equation}
has a unique root $0<z_4<z(v_0)$, since
$S_4(z(v_0))<p\ps$. The raw cycle at $v_4=v(z_4)<v_0$
delivers excess power $\mathcal R_4(z_4)$ in reduced units.

Among Taylor truncations in $z$, only the quartic gives a root of
$S_N(z)=p\ps$ in $[0,1]$ for every $0<p<1$ and every
engine. The constant and linear truncations equal $\ps$. The
quadratic has minimum $S_2(1)$, with
$S_2(1)/\ps\to1-4r^2/(1+r)^2>0$ as $\sig\to0$. For odd
$N\ge3$, Eq.~\eqref{eq:tail} gives $S_N>\pp_z\ge0$ on
$(0,1]$, as it does for even $N\ge6$ when
$r^4b^{N-4}>1$. These positive minima exclude sufficiently low
loads.

\subsection{Restoring the power constraint}\label{sec:project}

The raw cycle delivers excess power, so its period ratio lies
between $\tau_-$ and $\tau_+$. At fixed $v_4$, increasing the
period ratio to $\tau_+(v_4,p)$ raises $Q_h$, lowers $Q_c$, and
restores the target power. This allows a comparison with
proportional lengthening at equal power. The corrected efficiency
$\eta_4=\eta_+(v_4,p)$ satisfies
\begin{equation}
 \max\{\eta(v_4),\etafix(p)\}<\eta_4<\eta_{\max}(p),\quad 0<p<1 .
 \label{eq:ordered}
\end{equation}
Since $K$ increases on $[r,v_0]$ and $pK(v_0)<1$ by
Eq.~\eqref{eq:interior}, the longer branch is smooth throughout
this interval. By Eqs.~\eqref{eq:jac} and~\eqref{eq:pderiv},
its only stationary point is the strict maximum at $v_0$. Thus
$\eta_+(v,p)$ increases on $[r,v_0]$, and the corrected cycle
at $r<v_4<v_0$ outperforms proportional lengthening.

\begin{figure*}[t]
 \centering
 \includegraphics[width=\textwidth]{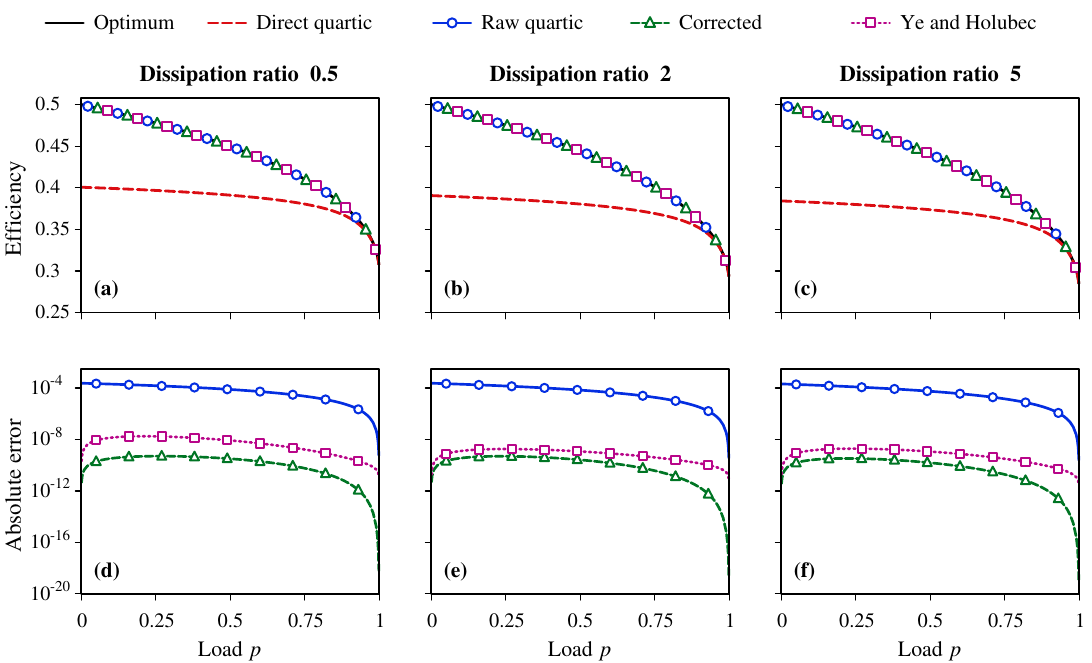}
 \caption{Efficiency estimates at $\ec=0.5$ for $\sig=0.5$, $2$, and $5$ from left to right.
 (a)--(c) The optimum (black solid), direct quartic (red dashed),
 raw and corrected estimates from the $z$ quartic (blue circles and green triangles),
 and the estimate of Ref.~\cite{YeHolubec2021} (magenta squares).
 The abscissa gives the target load. The direct and raw quartics
 need not deliver that load. Symbols are staggered for clarity.
 (d)--(f) Absolute errors $|\eta_{\mathrm{est}}-\eta_{\max}(p)|$
 for the three estimates shown by symbols. Both rows use the grid
 of Table~\ref{tab:errors}.}
 \label{fig:eff}
\end{figure*}
For a fixed engine as $p\to1^-$, both $z_4$ and $z(v_0)$
are asymptotic to $\epsilon\sqrt{\ps/(-d_2)}$. Their quartic
values differ by $\mathcal R_4(z(v_0))$. The parentheses in
Eq.~\eqref{eq:r4} tend to $1-r^4>0$, so this difference is
$\Theta(\epsilon^5)$, where $\Theta$ denotes bounds above and
below by positive constant multiples. Between the roots
$S_4'(z)\sim2d_2z$, giving $z(v_0)-z_4=\Theta(\epsilon^4)$ by
the mean value theorem. Since the derivative $v'(0)$ in
Eq.~\eqref{eq:inverse} and $\eta'(r)$ are positive,
$v_0-v_4=\Theta(\epsilon^4)$ and
\begin{equation}
 \eta_{\max}-\eta(v_4)=\Theta((1-p)^2). \label{eq:raworder}
\end{equation}

After correction, the smallest radicand in
Eq.~\eqref{eq:long} on $[v_4,v_0]$ occurs at $v_0$.
The expansion of $K(v_0)$ in Sec.~\ref{sec:share} gives
\begin{equation}
 1-pK(v_0)=\epsilon^2\left[\cos^2\theta_0+\OO(\epsilon)\right].
 \label{eq:slack}
\end{equation}
As in the allocation estimate, $K'(v)=\OO(\epsilon)$ on this
interval keeps $\partial_v\tau_+=-K'(v)/(2\sqrt{1-pK(v)})$
bounded. The period error is $\OO(\epsilon^4)$, and the
allocation error is $\Theta(\epsilon^4)$ since
$\alpha'(r)\ne0$. Substituting their weighted squares into
Eq.~\eqref{eq:losslaw} with $\mu\sim f/(2\epsilon)$ and
$\eta_4\to\eta^*>0$ gives
\begingroup
\postdisplaypenalty=10000
\begin{equation}
 \eta_{\max}-\eta_4=\Theta((1-p)^{7/2}).
 \label{eq:order}
\end{equation}
\endgroup
\mainresult{The performance bound and error scaling in
Eqs.~\eqref{eq:ordered} and~\eqref{eq:order} form our
fourth main result.}

As $p\downarrow0$, the simple zero of $S_4$ gives
$v_4=v_4(0)+\OO(p)$ with $r<v_4(0)<1$, where the value at zero
load is defined by continuity. Substituting
$p\tau_+=2-pK(v_4)/2+\OO(p^2)$ into Eq.~\eqref{eq:feasible}
and using Eq.~\eqref{eq:far} gives
\begin{equation}
 \eta_{\max}-\eta_4=\frac{\ec rb[1-v_4(0)]^2}{4(1+b)^2 v_4(0)}p+\OO(p^2).
 \label{eq:orderlow}
\end{equation}

\raggedbottom
\section{Numerical comparison}\label{sec:numerical}

We tested four estimates of $\eta_{\max}(p)$ at $\ec=0.5$,
$\sig\in\{0.5,2,5\}$, and $p=j/1000$ for $j=1,\ldots,999$.
Solving $\pp(v)=p\ps$ on each side of $r$ gave the efficiency
extrema, with $\eta(v_0)$ as the reference maximum. Independent
optimization over both times at $\pp=p\ps$ reproduced both
efficiencies to within $10^{-40}$ at every point. We compared the
raw and corrected estimates from the $z$ quartic in
Sec.~\ref{sec:inverse} with a direct quartic in $\tcold$ and
the method of Ye and Holubec \cite{YeHolubec2021}.

\begin{table}[!t]
 \caption{Maximum absolute errors in $\eta_{\max}(p)$ over
 999 loads at $\ec=0.5$. Of these three estimates, only
 the raw $z$ quartic exceeds the target power.}
 \label{tab:errors}
 \centering
 \setlength{\tabcolsep}{4pt}
\begin{tabular}{cccc}
\toprule
$\tilde{\sigma}$ & Raw & Corrected & Ye and Holubec \\
\midrule
$0.5$ & $2.374\times 10^{-4}$ & $5.069\times 10^{-10}$ & $1.77\times 10^{-8}$ \\
$2$ & $2.374\times 10^{-4}$ & $4.951\times 10^{-10}$ & $1.805\times 10^{-9}$ \\
$5$ & $2.09\times 10^{-4}$ & $3.33\times 10^{-10}$ & $1.925\times 10^{-9}$ \\
\bottomrule
\end{tabular}
\end{table}

For the direct quartic we expanded $\pp_{\tcold}/\ps$
[Eq.~\eqref{eq:px}] through fourth order in
$y=\tcold/\tcold^*-1$. For each of the three engines the
derivative of this polynomial divided by $y$ is a quadratic with
negative leading coefficient and negative discriminant. The quartic
thus decreases from unity to $-\infty$ for $y\ge0$. At each
load $p$ the unique $y>0$ giving the value $p$ determines
$\thot$ via Eq.~\eqref{eq:conic} and the efficiency via
Eq.~\eqref{eq:etav}.

Ye and Holubec \cite{YeHolubec2021} expanded the stationarity
condition at fixed power. In our notation the fourth-order
truncation of their Eq.~(B13) reads
\begin{equation}
 \sum_{n=0}^4 \frac{a^n}{n!}
 \left.\frac{d^{n+1}\eta_+(v(a),p)}{da^{n+1}}\right|_{a=0}=0.
 \label{eq:prior}
\end{equation}
At all $999\times3=2997$ points, Newton iteration from $a=0$ gave a root in
$(a_-,0)$ that locally maximizes the fifth-order Taylor
polynomial for efficiency. We evaluated Eq.~\eqref{eq:feasible}
there. This estimate and the corrected $z$ quartic enforce the
prescribed power, so we used Eq.~\eqref{eq:gap} to avoid subtracting
nearly equal efficiencies. For the direct and raw quartics we
subtracted the estimates from $\eta_{\max}(p)$ directly. These
differences measure approximation errors at the requested load,
since the actual loads can differ from $p$. We computed
Table~\ref{tab:errors} in Wolfram Language at working precisions
of 54 and 65 digits.

Only the direct quartic deviates visibly from the optimum at low
loads [Figs.~\ref{fig:eff}(a)--\ref{fig:eff}(c)], with maximum
absolute error $0.1158$. The raw $z$ quartic exceeds the
requested load by up to $2.927\times10^{-3}$ in absolute terms.
Figures~\ref{fig:eff}(d)--\ref{fig:eff}(f) show the effect of
correcting the period. At $\sig=2$ the correction is barely
visible in Fig.~\ref{fig:eff}(b) but reduces the maximum error
from $2.374\times10^{-4}$ to $4.951\times10^{-10}$
[Fig.~\ref{fig:eff}(e) and Table~\ref{tab:errors}].

Equation~\eqref{eq:prior} can lack a real root outside this grid,
as it does at $p=1/2$, $\sig=1/4$, and $\ec=91/100$
[Fig.~\ref{fig:convergence}(a)]. Negating the left side and
splitting the quadratic term equally gives a quadratic plus $a^2$
times a second quadratic. Both have positive leading coefficients.
Exact arithmetic in $\mathbb Q(\sqrt2)$ places their
discriminants in $(-0.844,-0.843)$ and $(-25065,-25064)$,
respectively. The sum is strictly positive for all real $a$. At
this load the corrected $z$ quartic gives efficiency
$0.8852$ with absolute error $7.336\times10^{-5}$.

\section{Conclusion and Outlook}\label{sec:end}

At every prescribed power $0<P<P^*$, the most efficient
cycle has a shorter period and a smaller hot time fraction
than the cycle obtained by lengthening both contacts in
proportion to their maximum-power durations. The difference
in efficiency measures the cost of retaining the maximum-power
time ratio at that power. Changing the allocation alone at
the longer period would lower the power. The rational
parameterization of stationary cycles in Eqs.~\eqref{eq:dur}
and~\eqref{eq:front} reduces the optimization to solving
$\pp(v)=p\ps$ for a single scaled time ratio $r<v<1$.
Power decreases strictly along this branch, so the root is
unique. Equations~\eqref{eq:gap} and~\eqref{eq:losslaw} establish
global optimality and quantify the cost of any departure
from the optimal contact times. At fixed power the extra heat
drawn per unit time is rejected to the cold reservoir, raising
the entropy production rate by $\ec/T_c$ times the excess heat
input rate. Both excess rates are governed by the same weighted
sum of squared deviations in period and allocation. This result
connects the power loss relation of Holubec and Ryabov
\cite{HolubecRyabov2016} with the entropy-current bound of
Ref.~\cite{ShengHuYe2026}.

The reservoir temperature ratio sets a sharp upper bound on the
fraction $\cost(p)$ of the optimal gain over $\eta^*$ that is
lost by retaining the maximum-power time ratio [Eq.~\eqref{eq:allloads}].
At $T_c/T_h=1/2$, proportional lengthening retains more than
$98.47\%$ of the gain for every $0<p<1$ and $\sig>0$. The
bound is approached as $p\to1^-$ at $\sig=T_c/T_h$, where
the isotherms produce equal entropy at maximum power. The
reciprocal ratio gives equal work losses and the widest
interval of feasible allocations. Near maximum power, the
relative separation of the two crossings of $\eta^*$ estimates
$1-\cost(p)$ without locating the optimum. Both quantities
approach the same limit. The relative width generally converges
faster. At one dissipation ratio for each temperature ratio,
the square-root correction to the retained fraction vanishes
and the ordering can reverse [Eq.~\eqref{eq:cancel}]. The crossings and the interval
endpoints also provide an allocation
whose longer cycle reduces the efficiency loss from order
$(1-p)^{1/2}$ to $\OO((1-p)^{3/2})$. At sufficiently low power
this estimate improves on proportional lengthening precisely
for $T_c/T_h<\sig\le T_h/T_c$.

The quartic expansion of power in the hot time fraction gives
a unique allocation at every $0<p<1$, even outside the radius
of convergence of the series. The resulting cycle exceeds
the prescribed power. Lengthening both contacts at the inferred
ratio restores that power and always yields a higher efficiency
than proportional lengthening from the maximum-power cycle
[Eq.~\eqref{eq:ordered}]. Near maximum power, the raw estimate
has an error of order $(1-p)^2$. After the period correction,
the squared deviations in Eq.~\eqref{eq:losslaw} sum to order
$(1-p)^4$. Their common weight $-d\ln\eta_{\max}/d\ln p$
diverges as $(1-p)^{-1/2}$, leaving an efficiency loss of order
$(1-p)^{7/2}$ [Eq.~\eqref{eq:order}]. For the engine in the
opening example, the correction reduces the maximum absolute
error over the 999 loads in Table~\ref{tab:errors} from
$2.374\times10^{-4}$ to $4.951\times10^{-10}$.

The equality of the two limits in Eq.~\eqref{eq:share} can
be tested without fitting the dissipation coefficients. At
each of several powers just below $P^*$, one could scan the
hot time fraction and adjust the period to maintain the
target power. Tracing both branches would locate the two
crossings of $\eta^*$ and the endpoints of the feasible
interval, giving $(\alpha_2-\alpha_1)/\Delta\alpha$. A second
measurement would compare the heat input rate under
proportional lengthening with the minimum over both contact
times at the same power. Together with $\eta^*$, these rates
determine $1-\cost(p)$ through $\eta=P/\dot Q_h$. Plots of
the two fractions against $\sqrt{1-p}$ should extrapolate to
the same intercept, generally with different slopes. A natural
theoretical extension is to include corrections of order
$t_i^{-2}$ to the entropy produced on each isotherm. Do the
curvature of power and the efficiency gradient at maximum
power still determine a common limit? Under what conditions
does the bound in Eq.~\eqref{eq:allloads} then hold over the
full power range?

\section*{Data Availability}
The data are available from the authors upon reasonable
request.

\begin{acknowledgments}
ZL acknowledges support from the Special Project for Cultivating Early-Career
Youth Talents in Science and Technology of Jiangxi Province (Grant No.
20244BCE52030) and the Research Startup Foundation for PhD Graduates of
Jiangxi Normal University (Grant No. 12023513).
X-Y thanks support from the National Natural Science Foundation of China No.~12465020. The authors used ChatGPT (OpenAI) to assist with
derivations and manuscript revision.
The authors take responsibility for content.
\end{acknowledgments}

\flushbottom
\bibliography{refs}
\end{document}